\documentclass[a4paper,11pt]{article}
\usepackage{jheppub}
\usepackage[utf8]{inputenc}
\usepackage[T1]{fontenc}
\usepackage{mathtools}
\usepackage{tikz}
\usetikzlibrary{decorations.pathmorphing,arrows.meta,positioning}

\newcommand{\dd}{\mathrm{d}}
\newcommand{\Kvec}{\boldsymbol{K}}
\newcommand{\lvec}{\boldsymbol{\ell}}
\newcommand{\bvec}{\boldsymbol{b}}
\newcommand{\qvec}{\boldsymbol{q}}
\newcommand{\rvec}{\boldsymbol{r}}
\newcommand{\zvec}{\boldsymbol{z}}

\newcommand{\kvec}{\boldsymbol{k}}
\newcommand{\xP}{x_{\mathbb{P}}}
\newcommand{\YP}{Y_{\mathbb{P}}}
\newcommand{\QP}{\mathcal{Q}_{\mathbb{P}}}
\newcommand{\GP}{\mathcal{G}_{\mathbb{P}}}
\newcommand{\PsiP}{\Psi_{\mathbb{P}}}

\newcommand{\qP}{q_{\mathbb{P}}}
\newcommand{\gP}{G_{\mathbb{P}}}
\newcommand{\Qs}{Q_s}
\newcommand{\Qsg}{Q_{s,g}}
\newcommand{\Qst}{\tilde{Q}_s}
\newcommand{\LQCD}{\Lambda_{\mathrm{QCD}}}

\title{\boldmath Large-distance asymptotics and coupled quantum evolutions of the diffractive quark TMD}

\author[a]{Lei Wang}
\affiliation[a]{Key Laboratory of Quark and Lepton Physics (MOE)\\
and Institute of Particle Physics, Central China Normal University,\\
No.\ 152 Luoyu Road, Wuhan, Hubei 430079, China}
\emailAdd{leiwang@ccnu.edu.cn}

\abstract{We study the coupled quantum evolutions of the diffractive quark transverse-momentum dependent distribution (quark DTMD) in the Colour Glass Condensate (CGC), combining collinearly improved BK (ciBK) evolution over the rapidity gap, coupled inhomogeneous DGLAP evolution, and Collins-Soper-Sterman (CSS) resummation in momentum space, coordinate space, and the double-logarithmic limit. Building on the existing CGC tree-level quark DTMD and coupled DGLAP formulation together with the three-representation CSS framework for the gluon channel, we isolate two quark-specific features beyond colour-factor rescaling. First, gluon saturation enforces a universal, positive inverse-sixth-power decay of the tree-level quark DTMD at large transverse coordinate, with a subleading correction flipping sign at large $x$. Combined with the inverse-fourth-power tail of the inclusive sea-quark TMD, this establishes a four-step large-distance hierarchy across small-$x$ TMDs and ensures convergence of the coordinate-space CSS transform without non-perturbative regulators. Second, because the Pomeron is gluon-dominated at small and moderate $x$, positive gluon-to-quark splitting strongly stabilises the quark CSS boundary condition against virtual-DGLAP negativity, shifting its zero crossing well above both single-component quark evolution and the coupled gluon channel. We also verify cancellation of the quark virtual anomalous dimension in the double-logarithmic limit, restore momentum conservation via a common infrared threshold, and examine ciBK evolution across two rapidity gaps: in the normalised double-gap ratio, low-momentum depletion from saturation-scale growth persists across all CSS schemes and threshold pairings, whereas near the peak the scheme spread can exceed the single-gap spread and the sign of the shift depends on threshold pairing.}


\begin{document}
\maketitle
\flushbottom

\section{Introduction}
\label{sec:intro}

A central objective of the experimental programme at the future Electron-Ion Collider (EIC)~\cite{Accardi:2012qut,Aschenauer:2017jsk,AbdulKhalek:2021gbh} and the proposed Large Hadron-Electron Collider (LHeC)~\cite{LHeC:2020van} is to establish unambiguous evidence for gluon saturation in heavy nuclei at high energies. In the high-density regime of Quantum Chromodynamics (QCD), non-linear recombination counterbalances bremsstrahlung growth and dynamically generates a semi-hard transverse momentum scale, the nuclear saturation momentum $\Qs(x,A)$, which rises both with the nuclear mass number $A$ and with the inverse longitudinal momentum fraction $1/x$. When $\Qs$ is appreciably larger than the confinement scale $\LQCD \sim 0.2\text{ GeV}$, the Colour Glass Condensate (CGC) effective theory provides a systematic first-principles framework for resumming multiple scattering and high-density non-linearities~\cite{McLerran:1993ni,McLerran:1993ka,Gelis:2010nm,Kovchegov:2012mbw,Balitsky:1995ub,Kovchegov:1999yj,Jalilian-Marian:1997qno,Jalilian-Marian:1997gr,Iancu:2000hn,Iancu:2001ad,Iancu:2015vea}. In practice, however, at the kinematics accessible to the EIC, $\Qs$ lies in the semi-hard ballpark of $1\text{ GeV}$, where inclusive observables at transverse momenta $K_\perp \sim \Qs$ are entangled with hadronisation and other non-perturbative effects. Conversely, inclusive hard processes at $Q \gg \Qs$ are dominated by small colour dipoles ($R \sim 1/Q \ll 1/\Qs$) that experience colour transparency and probe mainly the dilute tail of the nuclear gluon distribution.

Coherent hard diffraction in electron-nucleus ($eA$) deep inelastic scattering (DIS) offers a compelling way out of this dilemma~\cite{Wusthoff:1997fz,Hebecker:1997gp,Buchmuller:1998jv,Hautmann:1998xn,Hautmann:1999ui,Golec-Biernat:1999qor,Golec-Biernat:2001mm,Iancu:2021rup,Hatta:2022lzj,Beuf:2022kyp,Iancu:2022lcw,Hauksson:2024bvv}. In a coherent diffractive event, the nuclear target remains intact and is separated from the forward diffractive system by a large rapidity gap $\YP = \ln(1/\xP)$, where $\xP$ is the fraction of the nucleon longitudinal momentum transferred by the colourless exchange (the Pomeron). Because diffraction proceeds via elastic scattering, the cross-section is quadratic in the dipole scattering amplitude $T(R,\YP)$. This quadratic weighting strongly suppresses small dipoles and instead selects asymmetric partonic fluctuations of the virtual photon whose transverse extent is large, $R \sim 1/\Qs(\YP)$, even when the photon virtuality $Q$ or the transverse momentum $P_\perp$ of the measured hard jet is much larger than $\Qs$. In the simplest leading-order process---diffractive semi-inclusive deep inelastic scattering (SIDIS), $\gamma^* A \to q + X + A$, in which one measures a hard forward ``aligned jet'' (or leading hadron) carrying nearly all of the photon longitudinal momentum~\cite{Iancu:2020jch,Hatta:2022lzj,Hauksson:2024bvv}---the spectator antiquark is soft ($z_2 \sim \Qs^2/Q^2 \ll 1$) and semi-hard ($K_\perp \sim \Qs$). The same large-$R$ strong-scattering mechanism governs diffractive $(2+1)$-jet production in both the quark-antiquark~\cite{Iancu:2021rup,Iancu:2022lcw} and quark-gluon~\cite{Hauksson:2024bvv} channels, where a hard di-jet with relative momentum $P_\perp \gg \Qs$ is accompanied by a soft, semi-hard spectator parton whose recoil fixes the di-jet imbalance $K_\perp \sim \Qs \ll P_\perp$.

A notable development of the past few years is the recognition that these multi-scale diffractive processes obey transverse-momentum dependent (TMD) factorisation~\cite{Collins:1981uk,Collins:1981uw,Collins:1984kg,Collins:2011zzd,Boussarie:2023izj,Iancu:2021rup,Hatta:2022lzj,Iancu:2022lcw,Hauksson:2024bvv}, extending earlier small-$x$ TMD factorisation results for inclusive hard probes~\cite{Marquet:2009ca,Dominguez:2010xd,Dominguez:2011wm,Xiao:2017yya,Marquet:2017xwy,Altinoluk:2024zom,Caucal:2503.16162}. Although the CGC calculation is naturally performed in the dipole (projectile) frame---where the soft parton belongs to the light-cone wavefunction of the virtual photon---the softness condition $z_2 \ll 1$ permits transferring that parton from the projectile wavefunction to the target wavefunction. In the resulting target picture, the virtual photon is absorbed directly by a $t$-channel quark constituent of the Pomeron, while the spectator antiquark emerges in the $s$-channel with transverse momentum $-\Kvec$ and longitudinal fraction $1-x$ of the Pomeron momentum. To leading power in $K_\perp/Q$, the cross-section factorises into an elementary perturbative hard factor and a universal \emph{quark diffractive TMD} (quark DTMD), $F_q(x,\xP,K_\perp^2)$. Unlike collinear TMDs at moderate $x$, which must be parameterised non-perturbatively, the tree-level quark DTMD is calculable from first principles within the CGC: it saturates to a finite plateau for $K_\perp \lesssim \Qst(x) \equiv \sqrt{1-x}\,\Qs(\YP)$ and falls rapidly as $1/K_\perp^4$ at $K_\perp \gg \Qst(x)$~\cite{Hatta:2022lzj,Hauksson:2024bvv}.

Precisely because the tree-level distribution decays as $1/K_\perp^4$---two powers faster than the $1/K_\perp^2$ bremsstrahlung spectrum of perturbative QCD---its large-$K_\perp$ behaviour is extraordinarily sensitive to next-to-leading order (NLO) radiative corrections~\cite{Taels:2022tza,Caucal:2022ulg,Caucal:2023evv,Caucal:2023nci,Caucal:2024cdq,Caucal:2024vbv,Caucal:2510.08454}. When the hard scale $Q$, the semi-hard momentum $K_\perp$, the saturation scale $\Qs$, and the rapidity gap $\YP$ are widely separated, NLO emissions generate three distinct classes of large logarithms that must be resummed to all orders: high-energy logarithms $\alpha_s \YP$ inside the Pomeron, resummed by the non-linear Balitsky-Kovchegov (BK) equation with collinear improvement~\cite{Beuf:2014uia,Iancu:2015vea,Iancu:2015joa,Ducloue:2019ezk,Boussarie:2509.20236}; collinear logarithms $\alpha_s \ln(K_\perp^2/\Qs^2)$ within the diffractive final state, resummed by the coupled inhomogeneous Dokshitzer-Gribov-Lipatov-Altarelli-Parisi (DGLAP) equations~\cite{Gribov:1972ri,Altarelli:1977zs,Dokshitzer:1977sg} for the quark and gluon diffractive PDFs (DPDFs)~\cite{Hauksson:2024bvv}; and Sudakov double and single logarithms $\alpha_s \ln^2(Q^2/K_\perp^2)$ and $\alpha_s \ln(Q^2/K_\perp^2)$, resummed by the Collins-Soper-Sterman (CSS) evolution equation~\cite{Collins:1984kg,Collins:2011zzd,Mueller:2012uf,Mueller:2013wwa,Altinoluk:2024vgg,Shao:2024nor,Iancu:2512.11730}. Because the hard probe interacts only once with the $t$-channel parton emerging from the Pomeron, both the DGLAP and CSS equations are linear and universal; gluon saturation enters them solely through their first-principles initial and boundary conditions.

Very recently, Ref.~\cite{Iancu:2512.11730} carried out a detailed study of the CSS and DGLAP evolutions of the \emph{diffractive gluon TMD} relevant to back-to-back diffractive $q\bar{q}$ di-jets, comparing three representations of the CSS equation---in $K_\perp$-space~\cite{Ellis:1997ii,Shi:2023ejp,vanHameren:2501.02619,Caucal:2510.08454}, in $b_\perp$-space~\cite{Collins:2011zzd,Boussarie:2023izj}, and in the double-logarithmic approximation (DLA)~\cite{Ebert:2022cku,delRio:2024vvq,Caucal:2024cdq}---proving that gluon saturation produces a rapid $1/b_\perp^8$ decay of the tree-level gluon DTMD in coordinate space (eliminating the need for non-perturbative Sudakov regulators), and uncovering an unphysical negativity of the evolved gluon DTMD at large $K_\perp/Q$ and/or large $x$. Extending this programme to the \emph{diffractive quark TMD} is essential not only for diffractive SIDIS and quark-gluon di-jet channels, but also because the quark sector exhibits several qualitative and quantitative features that cannot be inferred from the gluon channel by a simple replacement of colour factors.

First, soft-gluon radiation from a fundamental quark is governed by the cusp coefficient $C_F = (N_c^2-1)/(2N_c) = 4/3$---a factor of $C_F/N_c = 4/9$ weaker than for a gluon---yielding markedly narrower Sudakov broadening in $K_\perp$, while the quark single-logarithmic virtual anomalous dimension is fixed by quark-number conservation to $\gamma_q = 3/4$, independent of the number of active flavours $N_f$ (in contrast to the gluon $\beta_0$). Second, in transverse-coordinate space, the tree-level quark amplitude involves order-one Bessel functions $J_1(K_\perp R)K_1(MR)$ rather than order-two $J_2(K_\perp R)K_2(MR)$, so its leading small-$K_\perp$ non-analyticity is $K_\perp^4 \ln K_\perp^2$ rather than $K_\perp^6 \ln K_\perp^2$. As a consequence, its two-dimensional Fourier transform decays asymptotically as $+1/b_\perp^6$ rather than $1/b_\perp^8$---two powers slower than the diffractive gluon, yet still rapidly convergent without any non-perturbative cutoff $b_{\max}$. By deriving alongside it the $+1/b_\perp^4$ tail of the inclusive small-$x$ sea-quark TMD~\cite{Marquet:2009ca,Xiao:2017yya}, we complete a transparent four-step large-$b_\perp$ hierarchy across small-$x$ TMDs: $1/b_\perp^2 \to 1/b_\perp^4 \to 1/b_\perp^6 \to 1/b_\perp^8$.

Third, the collinear evolution of the quark DPDF is intrinsically coupled to the gluon DPDF through the strictly positive splitting kernel $P_{qg}(\xi) = \frac{1}{2}[\xi^2+(1-\xi)^2]$. Since the Pomeron is gluon-dominated at small and moderate $x$ (with $x\gP/x\qP \sim 10\text{--}37$), the $g\to q\bar{q}$ channel acts as a strong positive source inside the quark CSS boundary condition $F_{q,0}(x,K_\perp^2)$. By comparing full coupled evolution against a single-component quark evolution ($D_q^{\rm solo}$, with $g\to q\bar{q}$ switched off from the start) and against the coupled gluon channel, we quantify this stabilisation: in the split-threshold MV baseline at $K_\perp = 10\text{ GeV}$, $g\to q\bar{q}$ feeding raises the quark negativity threshold by a factor of $2.48$ ($0.0972 \to 0.2414$) and leaves the quark positivity domain $11.0$ times wider in $x$ than the gluon domain ($0.0219$). Fourth, we examine the interplay of CSS and DGLAP evolution with high-energy ciBK evolution over the rapidity gap $\YP$ (which was omitted in Ref.~\cite{Iancu:2512.11730}) at theoretical hard-scale benchmarks $Q = 10$ and $40\text{ GeV}$. We show that an infrared kernel factor $h_q(\ell_\perp)$ accounts for the dominant part of the peak shift between standard $K_\perp$-space and $b_\perp$-space CSS solutions at $x \ge 0.20$. We also test the double-rapidity-gap normalised ratio $\mathcal{R}_Y(K_\perp)$ across all four CSS/IR schemes and both co-evolving and fixed threshold pairings: while low-$K_\perp$ depletion around $K_\perp = 0.5\text{ GeV}$ is consistent across all tested prescriptions, the intermediate peak region ($K_\perp \sim 1\text{--}2\text{ GeV}$) exhibits scheme- and pairing-dependent variations that must be accounted for alongside experimental kinematic constraints.

The paper is organised as follows. In Sect.~\ref{sec:tree}, we review the emergence of TMD factorisation for diffractive SIDIS in the colour dipole picture, present the tree-level quark DTMD in the McLerran-Venugopalan (MV) model, and discuss its non-cancellative numerical evaluation and geometric scaling properties. Section~\ref{sec:css} is devoted to the analytical formulation of the quark CSS evolution equation in $K_\perp$-space (Sect.~\ref{sec:css_k}), its matching to the coupled inhomogeneous $q\text{--}g$ DGLAP equations and momentum conservation (Sect.~\ref{sec:dglap}), the coordinate-space ($b_\perp$-space) formulation together with the exact $1/b_\perp^6$ asymptotic theorem and the four-step TMD hierarchy (Sect.~\ref{sec:css_b}), and the exact analytical solution in the double-logarithmic approximation (Sect.~\ref{sec:dla}). In Sect.~\ref{sec:numerics}, we present our numerical solutions in the MV model, first with tree-level boundary conditions (Sect.~\ref{sec:num_tree}), then examining coupled DGLAP evolution and the negativity phase diagram (Sect.~\ref{sec:num_neg}), and finally comparing all three CSS representations with coupled DGLAP matching, resolving the $K_\perp$- versus $b_\perp$-space peak shift, and testing positivity restoration via DLA+ (Sect.~\ref{sec:num_css_dglap}). Section~\ref{sec:cibk} incorporates collinearly improved BK evolution over the rapidity gap $\YP$ (for $C^2=1$ and a model reference scale $C^2=6.5$) and analyses the rapidity-gap ratio $\mathcal{R}_Y(K_\perp)$ and its kinematic reach within a momentum-conserving common-threshold baseline. Section~\ref{sec:conclusions} summarises our main conclusions and outlines perspectives for future work. Technical derivations of the large-$b_\perp$ asymptotics (including the subleading $b_\perp^{-2}$ correction and the inclusive sea-quark $1/b_\perp^4$ tail) and of the fixed-coupling DLA moments are collected in Appendices~\ref{app:bspace} and~\ref{app:moments}.

\section{TMD factorisation and the tree-level quark DTMD}
\label{sec:tree}

We begin by reviewing the leading-order description of coherent diffractive semi-inclusive DIS in high-energy electron-nucleus collisions within the colour dipole picture~\cite{Hatta:2022lzj,Hauksson:2024bvv}. This sets our notation, recalls the physical origin of the tree-level quark DTMD, and establishes the MV-model baseline that will serve as the initial condition for the quantum evolutions studied in subsequent sections.

We work in the dipole frame in which the exchanged virtual photon $\gamma^*$ is an ultrarelativistic right-mover with light-cone four-momentum $q^\mu = (q^+, -Q^2/(2q^+), \mathbf{0}_\perp)$ and $q^+ \gg Q$, while each nucleon in the heavy nuclear target ($A \gg 1$) moves to the left with $P_N^\mu = (0, P_N^-, \mathbf{0}_\perp)$. At small Bjorken-$x$, $x_{\mathrm{Bj}} = Q^2/(2q^+ P_N^-) \ll 1$, the coherence time $\tau_\gamma \sim 2q^+/Q^2$ of the virtual photon far exceeds the Lorentz-contracted nuclear longitudinal extent. The photon therefore fluctuates well before the interaction into a colour-singlet quark-antiquark ($q\bar{q}$) dipole, which scatters eikonally off the dense nuclear colour field and is put on-shell in the final state.

Let $(z_1, \kvec_1)$ and $(z_2, \kvec_2)$ denote the longitudinal momentum fractions ($z_1 + z_2 = 1$) and transverse momenta of the outgoing quark and antiquark, respectively. For coherent diffraction off a large homogeneous nucleus of transverse area $S_\perp$, the net transverse momentum transfer from the target is of order $1/R_A$ and negligible compared to the semi-hard scale $\Qs$, so the pair emerges back-to-back in the transverse plane: $\kvec_1 = -\kvec_2 \equiv \Kvec$. The squared invariant mass of the diffractive $q\bar{q}$ system is $M_{q\bar{q}}^2 = K_\perp^2/(z_1 z_2)$, and the fraction of the nucleon minus-momentum transferred by the Pomeron is
\begin{equation}
\xP = \frac{M_{q\bar{q}}^2 + Q^2}{2 q^+ P_N^-}
= x_{\mathrm{Bj}}\left(1 + \frac{K_\perp^2}{z_1 z_2 Q^2}\right),
\label{eq:xP_def}
\end{equation}
which defines the rapidity gap $\YP = \ln(1/\xP)$. Introducing the longitudinal fraction $x \equiv x_{\mathrm{Bj}}/\xP \in (0,1)$ of the Pomeron momentum carried by the struck quark,\footnote{In the literature on diffractive DIS this variable is frequently denoted by $\beta$; following Refs.~\cite{Hauksson:2024bvv,Iancu:2512.11730}, we denote it by $x$ since it is the longitudinal momentum fraction governed by the DGLAP evolution.} Eq.~\eqref{eq:xP_def} gives $z_1 z_2 = [x/(1-x)] K_\perp^2 / Q^2$.

At high virtuality $Q^2 \gg \Qs^2$, symmetric dipoles with $z_1 \sim z_2 \sim 1/2$ have tiny transverse sizes $R \sim 1/Q \ll 1/\Qs$; due to colour transparency, their elastic scattering amplitude is suppressed as $T(R) \sim R^2 \Qs^2 \sim \Qs^2/Q^2$, rendering their contribution to coherent diffraction higher twist ($\propto 1/Q^4$). The leading-twist ($\propto 1/Q^2$) contribution comes instead from strongly asymmetric ``aligned-jet'' configurations in which one fermion---say the antiquark---is very soft,
\begin{equation}
z_2 \simeq \frac{x}{1-x}\frac{K_\perp^2}{Q^2} \ll 1, \qquad z_1 = 1 - z_2 \simeq 1,
\label{eq:z2_aligned}
\end{equation}
while carrying semi-hard transverse momentum $K_\perp \sim \Qs$. In such configurations the effective dipole virtuality $\bar{Q}^2 = z_1 z_2 Q^2 \simeq [x/(1-x)] K_\perp^2 \equiv M^2$ is semi-hard rather than hard, so the dipole transverse size $R \sim 1/M \sim 1/\Qs$ is large enough to experience strong elastic scattering near the black-disk limit $T(R) \simeq 1$.

\begin{figure}[t]
\centering
\includegraphics[width=0.96\textwidth]{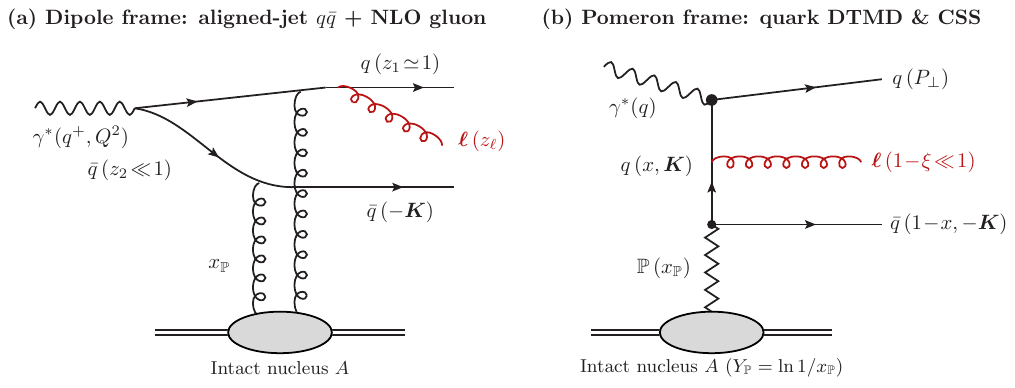}
\caption{Equivalent projectile (dipole) and target (Pomeron) descriptions of diffractive SIDIS and soft-gluon CSS evolution of the quark DTMD, drawn with AxoDraw2/JaxoDraw~\cite{Binosi:2003yf,Collins:2016aya}. In leading-twist diffractive SIDIS the hard scale is set by the photon virtuality $Q$ with $K_\perp \sim \Qs \ll Q$; in diffractive quark-gluon di-jet production the two hard jets carry relative momentum $P_\perp \sim Q$ with imbalance $K_\perp = |\kvec_1+\kvec_2| \ll P_\perp$.}
\label{fig:dipole_pomeron}
\end{figure}

When one measures the fast forward quark (the aligned jet, observed as a single jet or leading hadron) and integrates over the unmeasured soft spectator antiquark, the condition $z_2 \ll 1$ allows one to reinterpret the process in the target picture: the Pomeron emits a colour-singlet $q\bar{q}$ pair, the $s$-channel antiquark carries momentum fraction $1-x$ and transverse momentum $-\Kvec$, and the $t$-channel quark with fraction $x$ and transverse momentum $\Kvec$ absorbs the virtual photon (see Fig.~\ref{fig:dipole_pomeron}). For a transversely polarised virtual photon and a single tagged quark flavour (summing over both outgoing quarks and antiquarks multiplies the right-hand side by two), the leading-twist diffractive SIDIS cross-section takes the TMD-factorised form~\cite{Hatta:2022lzj,Hauksson:2024bvv}
\begin{equation}
\frac{\dd\sigma^{\gamma^*_T A \to q + X + A}}{\dd\YP\,\dd^2\Kvec}
= \frac{4\pi^2 \alpha_{\mathrm{em}}}{Q^2} \sum_f e_f^2 \, F_{q_f}^{(0)}(x,\xP,K_\perp^2),
\label{eq:sidis_fact}
\end{equation}
where $e_f$ is the fractional electric charge of quark flavour $f$ and the tree-level quark DTMD $F_q^{(0)}$ already includes the longitudinal weight $x$ (since $\dd\ln(1/x) = -\dd\YP$ at fixed $x_{\mathrm{Bj}}$):
\begin{equation}
F_q^{(0)}(x,\xP,K_\perp^2) \equiv \frac{\dd x\qP^{(0)}}{\dd^2\Kvec}
= \frac{S_\perp N_c}{4\pi^3}\, \PsiP(x,\xP,K_\perp^2), \qquad
\PsiP(x,\xP,K_\perp^2) = \frac{[\QP(x,\xP,K_\perp^2)]^2}{2\pi(1-x)}.
\label{eq:Fq_tree}
\end{equation}
All information about the dipole-nucleus interaction is encoded in the dimensionless scalar amplitude
\begin{equation}
\QP(x,\xP,K_\perp^2) \equiv M^2 \int_0^\infty \dd R\, R\, J_1(K_\perp R)\, K_1(MR)\, T(R,\YP),
\qquad M \equiv \sqrt{\frac{x}{1-x}}\,K_\perp \equiv a K_\perp,
\label{eq:QP_def}
\end{equation}
where $T(R,\YP) = 1 - S(R,\YP)$ is the elastic scattering amplitude of a fundamental $q\bar{q}$ colour dipole of size $R$ off the nucleus. By comparison, the tree-level gluon DTMD entering diffractive $q\bar{q}$ di-jet production has the analogous structure $F_g^{(0)} = [S_\perp(N_c^2-1)/(4\pi^3)]\,[\GP]^2/[2\pi(1-x)]$, with $\GP = M^2 \int_0^\infty \dd R\, R\, J_2(K_\perp R) K_2(MR) T_g(R,\YP)$ involving the adjoint dipole amplitude $T_g(R,\YP)$ and order-two Bessel functions~\cite{Iancu:2021rup,Iancu:2512.11730}. Throughout all numerical plots in this work we divide out the common geometric factor $S_\perp/(4\pi^3)$ while keeping the relative colour factors $N_c = 3$ and $N_c^2 - 1 = 8$ explicit, so that the reduced TMDs $\bar{F}_{q,g}$ are dimensionless and integrated DPDFs carry units of $\mathrm{GeV}^2$.

The behaviour of $\QP$ in the two opposite momentum regimes is physically transparent. Using the exact Bessel identity $\int_0^\infty \dd R\, R\, J_\nu(K_\perp R) K_\nu(MR) = (K_\perp/M)^\nu/(K_\perp^2 + M^2)$, replacing $T(R,\YP)$ by its black-disk limit $T=1$ yields $\QP|_{T=1} = \sqrt{x(1-x)}$ (and $\GP|_{T=1} = 1-x$), so that at low momenta $K_\perp \ll \Qst(x)$ the quark DTMD saturates to a constant plateau $\PsiP \simeq x/(2\pi)$, corresponding to quark occupation numbers of order unity inside the Pomeron. At high momenta $K_\perp \gg \Qst(x)$, colour transparency ($T(R) \propto R^2\Qs^2$) forces $\QP \propto \Qst^2(x)/K_\perp^2$, so that $\PsiP$ falls steeply as $\Qst^4(x)/K_\perp^4$. Writing $T(R) = 1 - S(R)$ puts Eq.~\eqref{eq:QP_def} in the subtracted form
\begin{equation}
\QP(x,\xP,K_\perp^2) = \sqrt{x(1-x)} - M^2 \int_0^\infty \dd R\, R\, J_1(K_\perp R)\, K_1(MR)\, S(R,\YP),
\label{eq:QP_sub}
\end{equation}
which is ideally suited for analytical small-$K_\perp$ expansions. When evaluating $\QP$ numerically at large $K_\perp$ and $x\to 1$ (where $1/M \ll 1/\Qs$), however, Eq.~\eqref{eq:QP_sub} suffers severe catastrophic cancellation between $\sqrt{x(1-x)}$ and an integral that equals it to many significant digits. In our numerical calculations we therefore evaluate Eq.~\eqref{eq:QP_def} directly in the scaled integration variable $u = MR$ (for $a \ge 0.5$) or $v = K_\perp R$ (for $a < 0.5$), writing
\begin{equation}
\mathcal{A}_\nu(x,K_\perp) = \int_0^\infty \dd u\, u\, J_\nu(u/a)\, K_\nu(u)\, T_\nu(u/M),
\qquad T_\nu(R) = -\mathrm{expm1}\!\left(-\nu\, h(R)\right),
\label{eq:direct_bessel}
\end{equation}
via composite Gauss-Legendre quadrature. This eliminates endpoint cancellation down to machine precision (for example, at $x = 0.99964$, $K_\perp = 80\text{ GeV}$, it returns $\bar{F}_q^{(0)} = 4.81\times 10^{-14}$ and $\bar{F}_g^{(0)} = 4.02\times 10^{-16}$ without spurious sign oscillations).

For the nuclear dipole $S$-matrix at moderate rapidity gap ($\alpha_s \YP \ll 1$), we adopt the regularised MV model~\cite{McLerran:1993ni,McLerran:1993ka,Hauksson:2024bvv}:
\begin{equation}
S(R) = \exp[-h(R)], \qquad
h(R) = \frac{Q_A^2 R^2}{2} \ln\!\left(\frac{2}{\Lambda R} + e\right), \qquad
S_g(R) = [S(R)]^2,
\label{eq:MV_model}
\end{equation}
where $\Lambda = 0.2\text{ GeV}$ and the large-$N_c$ relation $S_g = S^2$ connects the adjoint and fundamental dipoles. Following Ref.~\cite{Hauksson:2024bvv}, we fix the colour-charge density scale $Q_A^2$ by requiring the adjoint saturation scale $\Qsg^2 = 2.0\text{ GeV}^2$ to satisfy $T_g(2/\Qsg) = 1/2$, which uniquely determines $Q_A^2 = 0.15192\text{ GeV}^2$ and the fundamental saturation scale $\Qs^2 = 0.8775\text{ GeV}^2$ (from $T(2/\Qs) = 1/2$). In the simpler Gaussian Golec-Biernat-W\"usthoff (GBW) model~\cite{Golec-Biernat:1999qor,Golec-Biernat:2001mm}, $S_{\mathrm{GBW}}(R) = e^{-\Qs^2 R^2/4}$, both endpoint limits of the tree-level quark DTMD are analytic: $\PsiP/x \to \frac{1}{2\pi} e^{-2K_\perp^2/\Qs^2}$ as $x \to 0$, and $\QP/\sqrt{1-x} \to 1 - u + u^2 e^u E_1(u)$ with $u = K_\perp^2/\Qs^2(x)$ as $x \to 1$. Integrating $F_q^{(0)}$ over $\Kvec$ defines the tree-level quark DPDF,
\begin{equation}
x\qP^{(0)}(x,\xP,Q^2) \equiv \pi \int_0^{Q^2} \dd K_\perp^2\, F_q^{(0)}(x,\xP,K_\perp^2),
\label{eq:xq_tree}
\end{equation}
which converges rapidly for $Q^2 \gg \Qst^2(x)$ to $x\qP^{(0)}(x,\infty) = \frac{S_\perp N_c}{4\pi^3}\,\kappa_q(x)\, x(1-x)\Qs^2$, with a slowly varying dimensionless prefactor $\kappa_q(x)$ (in GBW, $\kappa_q(0)=1/4$ and $\kappa_q(1) = \frac{3\pi^2}{16}-1 \simeq 0.85055$).

\begin{figure}[t]
\centering
\includegraphics[width=\textwidth]{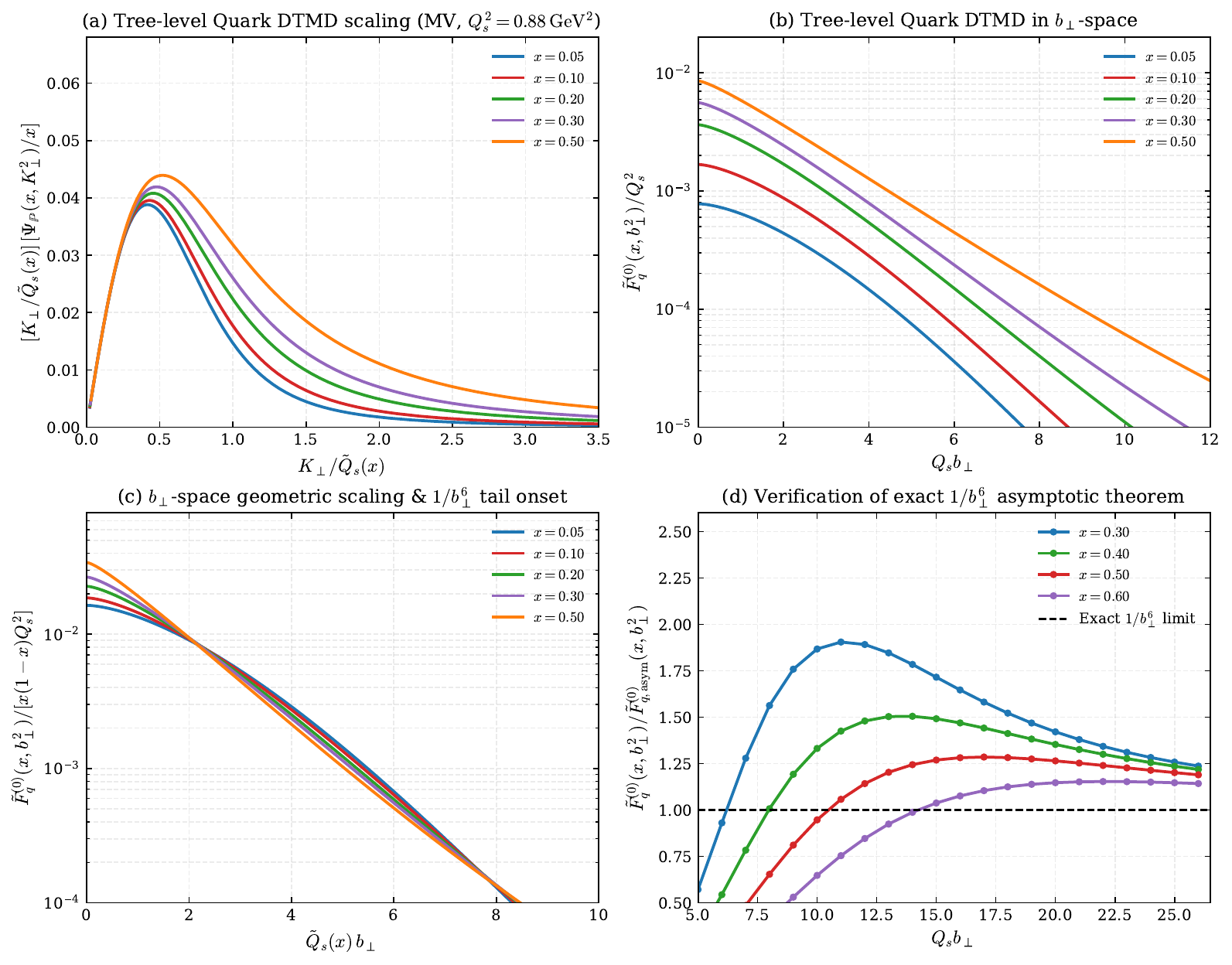}
\caption{Tree-level quark DTMD in the MV model ($\Qs^2 = 0.8775\text{ GeV}^2$, omitting the overall factor $S_\perp/(4\pi^3)$): (a) approximate geometric scaling of $[K_\perp/\Qst(x)][\PsiP(x,K_\perp^2)/x]$ versus $K_\perp/\Qst(x)$; (b) two-dimensional Fourier transform $\tilde{F}_q^{(0)}(x,b_\perp^2)/\Qs^2$ in coordinate space; (c) geometric scaling in $\Qst(x) b_\perp$ and emergence of the $1/b_\perp^6$ tail; (d) numerical verification of the exact $1/b_\perp^6$ asymptotic theorem~\eqref{eq:b6_theorem}, with the ratio approaching unity monotonically from above beyond each curve's intermediate maximum for $x=0.30,0.40,0.50,0.60$.}
\label{fig:tree_level}
\end{figure}

Figure~\ref{fig:tree_level}(a) displays the tree-level radial distribution $[K_\perp/\Qst(x)][\PsiP/x]$ in the MV model as a function of the scaling variable $K_\perp/\Qst(x)$ for five representative values of $x \in [0.05,0.50]$. In the saturation regime $K_\perp \lesssim \Qst(x)$, all curves peak around $K_\perp/\Qst(x) \simeq 0.5\text{--}0.6$ and exhibit approximate geometric scaling, while moderate scaling violations develop at larger $K_\perp$ due to the $x$-dependence of the dipole virtuality $M$. Panels (b)--(d) anticipate the coordinate-space transform $\tilde{F}_q^{(0)}(x,b_\perp^2)$ and its exact $1/b_\perp^6$ asymptotic behaviour, to which we return in detail in Sect.~\ref{sec:css_b} and Appendix~\ref{app:bspace}.

\section{CSS evolution: momentum versus coordinate representations}
\label{sec:css}

The leading-order quark DTMD in Eq.~\eqref{eq:Fq_tree} is independent of the hard scale $Q^2$; at tree level, the entire $Q^2$-dependence of the diffractive SIDIS cross-section~\eqref{eq:sidis_fact} resides in the $1/Q^2$ hard factor. Starting at NLO, soft and collinear gluon emissions introduce a genuine resolution-scale dependence into the quark DTMD, $F_q(x,\xP,K_\perp^2,Q^2)$. Following the methodology developed for the gluon DTMD in Ref.~\cite{Iancu:2512.11730}, we now formulate the three versions of the quark CSS evolution equation---in $K_\perp$-space, in $b_\perp$-space, and in DLA---and establish their exact matching to the coupled inhomogeneous $q\text{--}g$ DGLAP equations.

\subsection{CSS evolution in transverse-momentum space}
\label{sec:css_k}

In the dipole picture, the Sudakov double and single logarithms in diffractive SIDIS arise from final-state emissions of soft gluons by the hard struck quark after the collision with the nuclear shockwave, at angles outside the cone of the measured jet (Fig.~\ref{fig:dipole_pomeron}(a)). Because these final-state emissions occur well after the interaction with the nucleus, they factorise from the eikonal scattering amplitude and preserve TMD factorisation with the same hard factor as at tree level. Reinterpreted in the target picture (Fig.~\ref{fig:dipole_pomeron}(b)), they describe soft $s$-channel gluon radiation off the $t$-channel quark extracted from the Pomeron, with transverse momentum $\lvec$ and photon longitudinal fraction $z_\ell = \ell^+/q^+ \ll 1$.

In complete analogy with the gluon analysis of Ref.~\cite{Iancu:2512.11730} (but with the fundamental colour factor $C_F = (N_c^2-1)/(2N_c) = 4/3$ replacing $N_c$), the NLO final-state soft-gluon correction to the quark DTMD takes the form
\begin{align}
\Delta F_q^{\mathrm{fin}}(x,\xP,\Kvec,Q^2)
&= \frac{\alpha_s C_F}{\pi} \int \frac{\dd^2\lvec}{\pi \ell_\perp^2}
\int_{z_m}^{z_M} \frac{\dd z_\ell}{z_\ell} \nonumber\\
&\quad \times \left[ F_q^{(0)}\!\left(x'(z_\ell),\xP,\Kvec+\lvec\right)
- \Theta(Q^2 - \ell_\perp^2)\, F_q^{(0)}(x,\xP,\Kvec) \right],
\label{eq:DeltaFq_fin}
\end{align}
where the first term represents real emission (for which the Pomeron must supply transverse momentum $\Kvec+\lvec$ and minus-momentum fraction $x' = x/\xi$, with $\xi \equiv [1 + \ell_\perp^2/(z_\ell Q^2)]^{-1}$ the target-picture $q\to qg$ splitting fraction) and the second term represents the virtual correction. The lower integration limit $z_m = [x/(1-x)](\ell_\perp^2/Q^2) \sim \ell_\perp^2/Q^2$ follows from the kinematic bound $x' < 1$ ($\xi > x$), while the upper limit $z_M \simeq \ell_\perp/Q$ enforces large-angle emission outside the hard jet ($\theta_\ell \gtrsim \theta_q$).

Within the logarithmic window $\ell_\perp^2/Q^2 \ll z_\ell \ll \ell_\perp/Q$---equivalently $1 \gg 1-\xi \gg \xi_0 \equiv \ell_\perp/Q$---one may set $x' \simeq x$ in the real term, so that the $z_\ell$-integral yields $\frac{1}{2}\ln(Q^2/\ell_\perp^2)$. Differentiating with respect to $\ln Q^2$, restoring the one-loop running coupling $\alpha_s(\ell_\perp^2)$, and including the quark single-logarithmic virtual anomalous dimension $\gamma_q = 3/4$ (which originates from one-loop collinear-virtual corrections to the $t$-channel quark propagator and is fixed by quark-number conservation $\int_0^1 \dd\xi\, P_{qq}(\xi) = 0$), we obtain the $K_\perp$-space quark CSS evolution equation:
\begin{align}
\frac{\partial F_q(x,K_\perp^2,Q^2)}{\partial \ln Q^2}
&= \frac{C_F}{2\pi} \int \frac{\dd^2\lvec}{\pi \ell_\perp^2}\,\alpha_s(\ell_\perp^2)
\left[ F_q(x,|\Kvec+\lvec|^2,Q^2) - \Theta(Q-\ell_\perp)\, F_q(x,K_\perp^2,Q^2) \right] \nonumber\\
&\quad + \Theta(Q,\mu_0)\,\gamma_q \frac{\alpha_s(Q^2) C_F}{\pi}\, F_q(x,K_\perp^2,Q^2),
\label{eq:css_kspace}
\end{align}
where we suppress the spectator argument $\xP$ whenever it acts purely as an external parameter. Following Ref.~\cite{Iancu:2512.11730} (Eqs.~(3.6) and~(4.2)--(4.3)), we freeze the one-loop running coupling above the Landau pole and regulate the infrared onset of perturbative evolution smoothly via
\begin{equation}
\alpha_s(k_\perp^2) = \frac{\pi}{\beta_0 N_c \ln\!\left(\frac{k_\perp^2 + m_0^2}{\LQCD^2}\right)}, \qquad
\Theta(k_\perp,\mu_0) \equiv h(k_\perp;\mu_0) = \frac{k_\perp^2}{k_\perp^2 + \mu_0^2},
\label{eq:alphas_theta}
\end{equation}
with $N_c = 3$, $N_f = 3$, $\beta_0 = (11N_c - 2N_f)/(12N_c) = 3/4$, $\LQCD = 0.2\text{ GeV}$, and $m_0^2 = 0.36\text{ GeV}^2$.

Equation~\eqref{eq:css_kspace} is both infrared and ultraviolet finite: for $\ell_\perp \ll K_\perp$, real and virtual terms cancel pairwise, while for $\ell_\perp \gg K_\perp$, $F_q(x,\ell_\perp^2,Q^2)$ falls at least as $1/\ell_\perp^2$, ensuring rapid UV convergence. Splitting the virtual integral at $\ell_\perp = K_\perp$ exposes the physical structure of the evolution:
\begin{align}
\frac{\partial F_q(x,K_\perp^2,Q^2)}{\partial \ln Q^2}
&= \frac{C_F}{2\pi} \int \frac{\dd^2\lvec}{\pi \ell_\perp^2}\,\alpha_s(\ell_\perp^2)
\left[ F_q(x,|\Kvec+\lvec|^2,Q^2) - \Theta(K_\perp - \ell_\perp)\, F_q(x,K_\perp^2,Q^2) \right] \nonumber\\
&\quad - \frac{C_F}{2\pi} \int_{K_\perp^2}^{Q^2} \frac{\dd\ell_\perp^2}{\ell_\perp^2}\,\alpha_s(\ell_\perp^2)\, F_q(x,K_\perp^2,Q^2) \nonumber\\
&\quad + \Theta(Q,\mu_0)\,\gamma_q \frac{\alpha_s(Q^2) C_F}{\pi}\, F_q(x,K_\perp^2,Q^2).
\label{eq:css_kspace_split}
\end{align}
The first line is a BFKL-like recoil kernel that conserves transverse momentum exactly at the emission vertex; the second line generates the Sudakov double logarithms ($\propto \alpha_s C_F \ln^2(Q^2/K_\perp^2)$) and single logarithms ($\propto \gamma_q \alpha_s C_F \ln(Q^2/K_\perp^2)$). We emphasise one important phenomenological caveat regarding the observable mapping: Eq.~\eqref{eq:css_kspace} describes the universal CSS evolution of the quark DTMD itself. Promoting it to a complete NLO cross-section for a specific jet-defined diffractive SIDIS measurement additionally requires the jet-radius-dependent single-logarithmic jet function (for finite $R_{\mathrm{jet}}$)~\cite{Caucal:2024vbv}, the fixed-order hard factor, and power-suppressed $Y$-term matching in the region $K_\perp \sim Q$.

\subsection{Boundary condition and coupled inhomogeneous DGLAP evolution}
\label{sec:dglap}

Since Eq.~\eqref{eq:css_kspace} is first order in $\ln Q^2$ and governs the evolution above $K_\perp^2$, it must be supplemented with a boundary condition at $Q^2 = K_\perp^2$,
\begin{equation}
F_q(x,K_\perp^2,Q^2 = K_\perp^2) = F_{q,0}(x,K_\perp^2),
\label{eq:css_bc_def}
\end{equation}
with $F_q$ frozen to $F_{q,0}$ for $K_\perp \ge Q$. When $K_\perp \lesssim \Qs$, the tree-level distribution $F_q^{(0)}(x,K_\perp^2)$ provides a valid boundary condition. At higher transverse momenta $\Qs \ll K_\perp \ll Q$, however, NLO corrections enhanced by the collinear logarithm $\ln(K_\perp^2/\Qs^2)$ generate a perturbative $1/K_\perp^2$ tail that overwhelms the tree-level $1/K_\perp^4$ fall-off and must be resummed via DGLAP evolution.

The origin of this DGLAP contribution is already visible inside Eq.~\eqref{eq:DeltaFq_fin}. Changing variables from $z_\ell$ to $\xi$ and isolating the rapidity logarithm $\ln(1/\xi_0)$ via the identity
\begin{equation}
\int_x^{1-\xi_0} \frac{\dd\xi}{1-\xi}\, F_q^{(0)}\!\left(\frac{x}{\xi}\right)
= \ln\frac{1}{\xi_0}\, F_q^{(0)}(x)
+ \int_x^1 \frac{\dd\xi}{(1-\xi)_+}\, F_q^{(0)}\!\left(\frac{x}{\xi}\right) + \mathcal{O}(\xi_0),
\label{eq:plus_split}
\end{equation}
the logarithm $\ln(1/\xi_0)$ feeds Eq.~\eqref{eq:css_kspace}, while the remainder in the strongly ordered regime $\ell_\perp \simeq K_\perp \gg |\Kvec+\lvec| \sim \Qs$ reproduces the singular part of a single $q\to qg$ DGLAP step proportional to $1/K_\perp^2$ times the integrated quark DPDF. Including initial-state emissions in the dipole wavefunction~\cite{Hauksson:2024bvv} reconstructs both the full non-singular $P_{qq}^{(+)}(\xi)$ splitting function and the off-diagonal $g\to q\bar{q}$ splitting $P_{qg}(\xi)$ fed by the gluon DPDF $x\gP$.

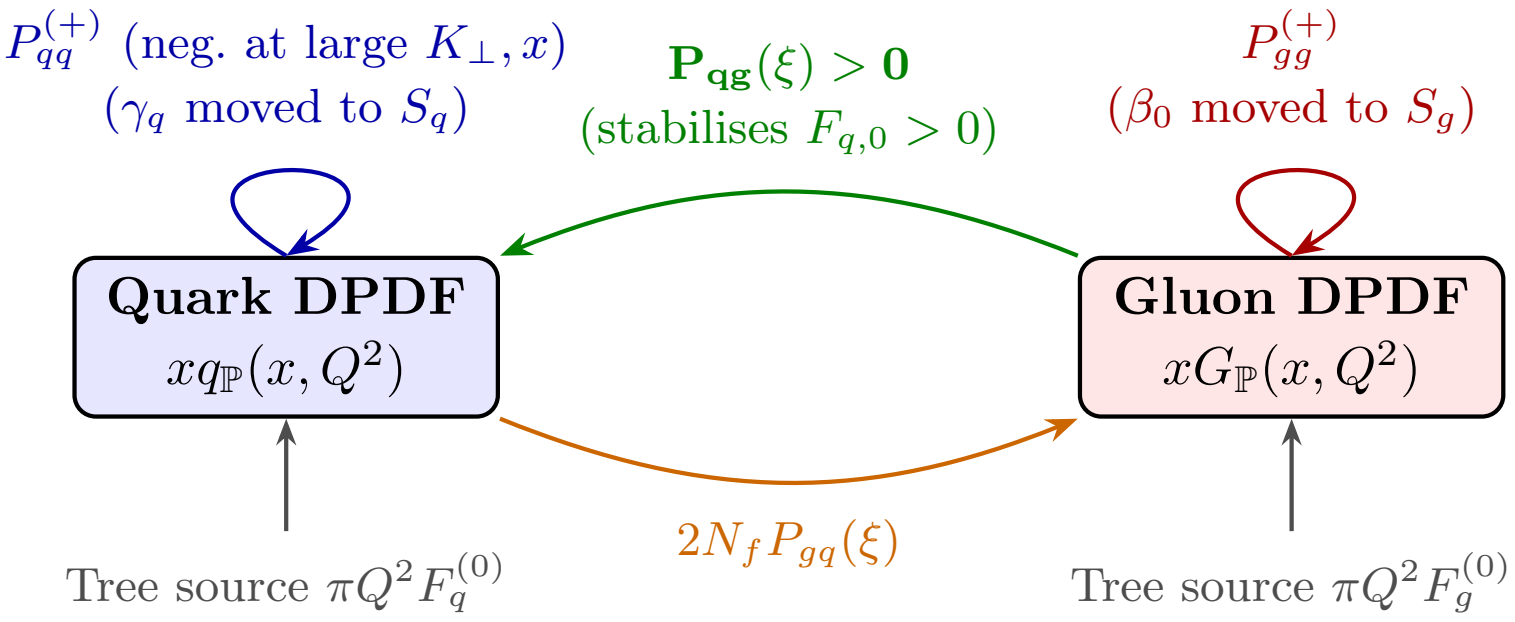
\begin{figure}[t]
\centering
\begin{tikzpicture}[scale=0.95, every node/.style={font=\small}]
  \node[draw,thick,rounded corners=4pt,fill=blue!10,minimum width=2.8cm,minimum height=1.0cm,align=center] (Q) at (-3.5,0) {\textbf{Quark DPDF}\\ $x\qP(x,Q^2)$};
  \node[draw,thick,rounded corners=4pt,fill=red!10,minimum width=2.8cm,minimum height=1.0cm,align=center] (G) at (3.5,0) {\textbf{Gluon DPDF}\\ $x\gP(x,Q^2)$};

  \draw[-{Stealth[length=6pt]},thick,green!50!black] (G.north west) to[bend right=22] node[above=3pt,align=center,font=\footnotesize] {$\mathbf{P_{qg}(\xi) > 0}$\\(stabilises $F_{q,0} > 0$)} (Q.north east);
  \draw[-{Stealth[length=6pt]},thick,orange!80!black] (Q.south east) to[bend right=22] node[below=3pt,font=\footnotesize] {$2 N_f P_{gq}(\xi)$} (G.south west);

  \draw[-{Stealth[length=6pt]},thick,blue!65!black] (Q.north) .. controls (-4.8,1.35) and (-2.2,1.35) .. (Q.north) node[midway,above=3pt,align=center,font=\footnotesize] {$P_{qq}^{(+)}$ (neg.\ at large $K_\perp,x$)\\($\gamma_q$ moved to $S_q$)};
  \draw[-{Stealth[length=6pt]},thick,red!65!black] (G.north) .. controls (2.2,1.35) and (4.8,1.35) .. (G.north) node[midway,above=3pt,align=center,font=\footnotesize] {$P_{gg}^{(+)}$\\($\beta_0$ moved to $S_g$)};

  \draw[-{Stealth[length=5pt]},thick,gray!60!black] (-3.5,-1.35) -- (Q.south) node[pos=0,below,font=\footnotesize] {Tree source $\pi Q^2 F_q^{(0)}$};
  \draw[-{Stealth[length=5pt]},thick,gray!60!black] (3.5,-1.35) -- (G.south) node[pos=0,below,font=\footnotesize] {Tree source $\pi Q^2 F_g^{(0)}$};
\end{tikzpicture}
\caption{Structure of the coupled inhomogeneous $q\text{--}g$ DGLAP system~\eqref{eq:dglap_q}--\eqref{eq:dglap_g} and the sign competition inside the quark CSS boundary condition $F_{q,0}(x,K_\perp^2)$. Once the virtual piece $\gamma_q = 3/4$ is absorbed into the Sudakov exponent $S_q$, the diagonal convolution $P_{qq}^{(+)} \otimes x\qP$ is negative across the perturbative large-$K_\perp$, moderate-$x$ regime, whereas the off-diagonal gluon feeding $P_{qg} \otimes x\gP$ is strictly positive.}
\label{fig:dglap_coupling}
\end{figure}

Putting the tree-level source together with the resummed collinear splittings, the single-flavour quark DPDF $x\qP(x,Q^2)$ and the gluon DPDF $x\gP(x,Q^2)$ obey the coupled inhomogeneous DGLAP equations~\cite{Hauksson:2024bvv}\footnote{In Eq.~(6.11) of Ref.~\cite{Hauksson:2024bvv}, which writes the coupled system in $(G,q)$ order, the second row was printed as $(P_{qq}, P_{qg})$ instead of $(P_{qg}, P_{qq})$; Eqs.~\eqref{eq:dglap_q}--\eqref{eq:dglap_g} use the standard quark-gluon splitting matrix.}
\begin{align}
\frac{\partial x\qP(x,Q^2)}{\partial \ln Q^2}
&= \pi Q^2 F_q^{(0)}(x,Q^2) \nonumber\\
&\quad + h_q(Q)\frac{\alpha_s(Q^2)}{2\pi} \int_x^1 \dd\xi \left[
P_{qq}(\xi)\,\frac{x}{\xi}\qP\!\left(\frac{x}{\xi},Q^2\right)
+ P_{qg}(\xi)\,\frac{x}{\xi}\gP\!\left(\frac{x}{\xi},Q^2\right) \right],
\label{eq:dglap_q}\\
\frac{\partial x\gP(x,Q^2)}{\partial \ln Q^2}
&= \pi Q^2 F_g^{(0)}(x,Q^2) \nonumber\\
&\quad + h_g(Q)\frac{\alpha_s(Q^2)}{2\pi} \int_x^1 \dd\xi \left[
2 N_f P_{gq}(\xi)\,\frac{x}{\xi}\qP\!\left(\frac{x}{\xi},Q^2\right)
+ P_{gg}(\xi)\,\frac{x}{\xi}\gP\!\left(\frac{x}{\xi},Q^2\right) \right],
\label{eq:dglap_g}
\end{align}
where $h_i(Q) \equiv \Theta(Q,\mu_{0,i})$ smoothly switches on the DGLAP evolution around the saturation scale $\mu_{0,i} \sim Q_{s,i}$, and the leading-order splitting functions are
\begin{align}
P_{qq}(\xi) &= C_F\left[\frac{1+\xi^2}{(1-\xi)_+} + \frac{3}{2}\delta(1-\xi)\right] \equiv P_{qq}^{(+)}(\xi) + 2 C_F \gamma_q \delta(1-\xi), \nonumber\\
P_{qg}(\xi) &= \frac{1}{2}\left[\xi^2 + (1-\xi)^2\right], \qquad
P_{gq}(\xi) = C_F \frac{1+(1-\xi)^2}{\xi}, \nonumber\\
P_{gg}(\xi) &= 2N_c\left[\frac{\xi}{(1-\xi)_+} + \frac{1-\xi}{\xi} + \xi(1-\xi) + \beta_0 \delta(1-\xi)\right]
\equiv P_{gg}^{(+)}(\xi) + 2N_c \beta_0 \delta(1-\xi).
\label{eq:split_funcs}
\end{align}
As we verify in Sect.~\ref{sec:dla}, exact compatibility with the DGLAP equation~\eqref{eq:dglap_q} holds strictly within the double-logarithmic approximation (DLA) and fixes the matched quark CSS boundary condition at $Q^2 = K_\perp^2$:
\begin{align}
F_{q,0}(x,K_\perp^2) &= F_q^{(0)}(x,K_\perp^2) \nonumber\\
&\quad + h_q(K_\perp)\frac{\alpha_s(K_\perp^2)}{2\pi^2 K_\perp^2}
\int_x^1 \dd\xi \left[
P_{qq}^{(+)}(\xi)\,\frac{x}{\xi}\qP\!\left(\frac{x}{\xi},K_\perp^2\right)
+ P_{qg}(\xi)\,\frac{x}{\xi}\gP\!\left(\frac{x}{\xi},K_\perp^2\right) \right].
\label{eq:Fq0_matched}
\end{align}
In the full $K_\perp$-space equation~\eqref{eq:css_kspace}, integrating over the finite disk $K_\perp < Q$ leaves non-local recoil remainders (at fixed coupling, real-minus-virtual weighting leaves $\ln(1-p^2/Q^2)$ inside the disk and $-\ln(1-Q^2/p^2)$ from momenta $p>Q$), which produce the few-percent deviations of the disk area from unity documented in Sect.~\ref{sec:num_css_dglap}. Notice also the sign competition illustrated in Fig.~\ref{fig:dglap_coupling}: once the virtual delta-function term $2C_F\gamma_q\delta(1-\xi)$ is transferred into the Sudakov evolution, the diagonal convolution $P_{qq}^{(+)} \otimes x\qP$ is negative throughout the perturbative large-$K_\perp$, moderate-$x$ regime (though at low momentum it can turn slightly positive, e.g.\ $+3.82\times 10^{-4}$ at $x=0.10, K_\perp=0.508\text{ GeV}$), whereas the off-diagonal gluon feeding $P_{qg} \otimes x\gP$ is strictly positive everywhere.

A subtle theoretical point concerning the choice of infrared thresholds $\mu_{0,q}$ and $\mu_{0,g}$ in Eqs.~\eqref{eq:dglap_q}--\eqref{eq:dglap_g} deserves special attention. The four bare splitting kernels satisfy the standard momentum sum rules $\int_0^1 \dd z\, z[P_{qq}(z) + P_{gq}(z)] = 0$ and $\int_0^1 \dd z\, z[2N_f P_{qg}(z) + P_{gg}(z)] = 0$. Defining the total quark-singlet and gluon momentum fractions $M_\Sigma(Q^2) \equiv 2N_f \int_0^1 \dd x\, x\qP(x,Q^2)$ and $M_g(Q^2) \equiv \int_0^1 \dd x\, x\gP(x,Q^2)$, subtracting the tree-level source terms leaves a homogeneous momentum residual
\begin{equation}
\left.\frac{\partial(M_\Sigma + M_g)}{\partial \ln Q^2}\right|_{\mathrm{hom}}
= \frac{\alpha_s(Q^2)}{2\pi}\left[h_q(Q) - h_g(Q)\right]
\left(-\frac{4 C_F}{3} M_\Sigma + \frac{N_f}{3} M_g\right).
\label{eq:mom_cons}
\end{equation}
Whenever one assigns distinct thresholds to quarks and gluons ($\mu_{0,q}^2 = \Qs^2 \neq \mu_{0,g}^2 = \Qsg^2$, as is natural if one matches each species to its own saturation scale), $h_q(Q) \neq h_g(Q)$ breaks homogeneous momentum conservation at intermediate scales $Q \sim \Qs$; conversely, adopting a \emph{common threshold} $\mu_{0,q}^2 = \mu_{0,g}^2 = \mu_0^2$ enforces homogeneous momentum conservation identically at all $Q^2$. In Sect.~\ref{sec:numerics} we present split-threshold MV benchmarks for direct comparison with the individual saturation scales, while in Sect.~\ref{sec:cibk} we adopt the strictly momentum-conserving common-threshold baseline $\mu_0^2 = \Qsg^2(\YP)$ together with its variation band $\mu_0^2 \in [\Qs^2, 2\Qsg^2]$.

\subsection{CSS evolution in \texorpdfstring{$b_\perp$}{b\_perp}-space and the exact \texorpdfstring{$1/b_\perp^6$}{1/b\_perp\^{}6} asymptotic theorem}
\label{sec:css_b}

In traditional TMD factorisation at moderate $x$, the CSS equation is almost universally solved in transverse-coordinate space ($b_\perp$-space) via the two-dimensional Fourier transform
\begin{equation}
\tilde{F}_q(x,b_\perp^2,Q^2) \equiv \int \frac{\dd^2\Kvec}{(2\pi)^2}\, e^{i\Kvec\cdot\bvec}\, F_q(x,K_\perp^2,Q^2)
= \frac{1}{2\pi} \int_0^\infty \dd K_\perp\, K_\perp\, J_0(K_\perp b_\perp)\, F_q(x,K_\perp^2,Q^2),
\label{eq:FT_def}
\end{equation}
which converts the non-local transverse-momentum convolution in Eq.~\eqref{eq:css_kspace} into a local multiplicative equation. At fixed coupling, shifting $\Kvec \to \Kvec - \lvec$ in the real term and using the exact identity $\int_0^\infty \frac{\dd u}{u}[J_0(u) - \Theta(Q b_\perp - u)] = -\ln(Q b_\perp/c_0)$ with $c_0 = 2 e^{-\gamma_E} \simeq 1.12292$ maps the momentum-space kernel onto $-\frac{1}{2}\int_{\mu_b^2}^{Q^2} \frac{\dd\ell_\perp^2}{\ell_\perp^2}$, where $\mu_b \equiv c_0/b_\perp$. Restoring the running coupling and the smooth infrared regulator $\Theta(\ell_\perp,\mu_0)$ yields the $b_\perp$-space quark CSS equation,
\begin{equation}
\frac{\partial \tilde{F}_q(x,b_\perp^2,Q^2)}{\partial \ln Q^2}
= -\frac{C_F}{\pi} \left[
\frac{1}{2} \int_{\mu_b^2}^{Q^2} \frac{\dd\ell_\perp^2}{\ell_\perp^2}\,\Theta(\ell_\perp,\mu_0)\,\alpha_s(\ell_\perp^2)
- \Theta(Q,\mu_0)\,\gamma_q\,\alpha_s(Q^2) \right] \tilde{F}_q(x,b_\perp^2,Q^2).
\label{eq:css_bspace}
\end{equation}
Its exact solution is immediately obtained in closed form, and transforming back to momentum space gives the $b_\perp$-space prediction for the quark DTMD:
\begin{equation}
F_q^{(b)}(x,K_\perp^2,Q^2)
= 2\pi \int_0^\infty \dd b_\perp\, b_\perp\, J_0(K_\perp b_\perp)\,
\tilde{F}_{q,0}(x,\mu_b^2)\,\exp\!\left[-S_q(\mu_b^2,Q^2)\right],
\label{eq:Fq_bspace_sol}
\end{equation}
where the quark Sudakov exponent reads
\begin{equation}
S_q(\mu^2,Q^2) = \frac{C_F}{\pi} \int_{\mu^2}^{Q^2} \frac{\dd\ell_\perp^2}{\ell_\perp^2}\,
\Theta(\ell_\perp,\mu_0)\,\alpha_s(\ell_\perp^2)
\left[\frac{1}{2}\ln\frac{Q^2}{\ell_\perp^2} - \gamma_q\right]
\quad (\mu < Q;\; S_q = 0\;\text{otherwise}).
\label{eq:Sudakov_q}
\end{equation}

Two remarks are essential here. First, as emphasised in Ref.~\cite{Iancu:2512.11730}, although Eqs.~\eqref{eq:css_kspace} and~\eqref{eq:css_bspace} are Fourier transforms of one another, their solutions are not strictly identical because the boundary conditions are formulated locally in different spaces ($Q^2 = K_\perp^2$ versus $Q^2 = \mu_b^2$) and do not commute with the Fourier transform. In $b_\perp$-space, the boundary function $\tilde{F}_{q,0}(x,\mu_b^2)$ must reduce to the tree-level transform $\tilde{F}_q^{(0)}(x,b_\perp^2)$ in the saturation domain $\mu_b \lesssim \mu_0$, while at large $\mu_b \gg \mu_0$ the Fourier phase $e^{i\Kvec\cdot\bvec}$ becomes negligible for $K_\perp \lesssim \mu_b$ and $\tilde{F}_{q,0}(x,\mu_b^2) \simeq x\qP(x,\mu_b^2)/(2\pi)^2$. A smooth global interpolation between these two regimes is provided by~\cite{Iancu:2512.11730}
\begin{equation}
\tilde{F}_{q,0}(x,\mu_b^2)
= \frac{x\qP\!\left(x,\min(\mu_b,Q)^2\right)}{x\qP^{(0)}\!\left(x,\min(\mu_b,Q)^2\right)}\,
\tilde{F}_q^{(0)}(x,b_\perp^2),
\label{eq:bspace_bc}
\end{equation}
which is positive definite for all $b_\perp$ whenever $\tilde{F}_q^{(0)}(x,b_\perp^2) \ge 0$. (For any monotonic dipole amplitude satisfying $T(0)=0$ and $T'(R)\ge 0$, integration by parts in Eq.~\eqref{eq:QP_def} expresses the Fourier transform of $\QP$ as a positive superposition $\int_0^\infty \dd R\, T'(R)\, 2a^3 R^4/(\pi D^3)$ with $D^2 = [b_\perp^2+(1+a^2)R^2]^2 - 4b_\perp^2 R^2$, guaranteeing global positivity of $\tilde{F}_q^{(0)}$ upon self-convolution.) Notice also two structural differences between Eqs.~\eqref{eq:css_kspace} and~\eqref{eq:css_bspace}: Eq.~\eqref{eq:css_bspace} replaces the exact Bessel-weighted transform of $\Theta(\ell_\perp,\mu_0)$ by a step lower limit $\mu_b^2$ (a subleading approximation around $\mu_0 b_\perp \sim 1$), and it multiplies the Sudakov integrand by $\Theta(\ell_\perp,\mu_0)$, whereas the standard $K_\perp$-space equation~\eqref{eq:css_kspace} does not multiply the $\lvec$-kernel by $\Theta(\ell_\perp,\mu_0)$. We will show in Sect.~\ref{sec:num_css_dglap} that this infrared kernel difference is the dominant source of the peak shift between the two representations at $x \ge 0.20$.

Second, a priori the inverse Hankel transform~\eqref{eq:Fq_bspace_sol} extends to arbitrarily large separations $b_\perp \gg 1/\LQCD$, where non-perturbative physics normally forces one to introduce an ad-hoc regulator such as the $b_*$-prescription and a non-perturbative Sudakov factor~\cite{Collins:2011zzd}. Here, however, gluon saturation renders the integral rapidly convergent from first principles. As we prove in detail in Appendix~\ref{app:bspace}, the large-$b_\perp$ behaviour of $\tilde{F}_q^{(0)}(x,b_\perp^2)$ is governed entirely by the leading non-analyticity of $F_q^{(0)}(x,K_\perp^2)$ at $K_\perp \to 0$ (since all analytic powers $K_\perp^{2n}$ transform into derivatives of $\delta^{(2)}(\bvec)$ and vanish identically for $b_\perp > 0$). Expanding $J_1(K_\perp R)$ and $K_1(MR)$ inside Eq.~\eqref{eq:QP_sub} for any dipole $S$-matrix possessing finite moments $I_n \equiv \int_0^\infty \dd R\, R^n S(R)$ yields a leading non-analytic term $\PsiP|_{\text{non-an}} = -\frac{x^2 I_3}{8\pi(1-x)^2} K_\perp^4 \ln K_\perp^2$. Applying $(-\nabla_b^2)^2$ to $\int \frac{\dd^2\Kvec}{(2\pi)^2} e^{i\Kvec\cdot\bvec} \ln K_\perp^2 = -1/(\pi b_\perp^2)$ produces our \textbf{exact large-$b_\perp$ asymptotic theorem} for the tree-level quark DTMD:
\begin{align}
\tilde{\Psi}_{\mathbb{P}}(x,b_\perp^2)
&\underset{b_\perp \gg 1/\Qst(x)}{\simeq}
+\frac{8\,x^2 I_3}{\pi^2 (1-x)^2\, b_\perp^6}
= \frac{64\,c_2}{\pi^2}\,\frac{x^2}{(1-x)^2\,\Qs^4 b_\perp^6}, \nonumber\\
\frac{\tilde{F}_q^{(0)}(x,b_\perp^2)}{\tilde{F}_q^{(0)}(x,0)}
&\underset{b_\perp \gg 1/\Qst(x)}{\simeq}
\frac{256\,c_2}{\kappa_q(x)}\,\frac{x}{(\Qst(x) b_\perp)^6},
\label{eq:b6_theorem}
\end{align}
where $c_2 \equiv (\Qs^4/8) I_3$ is a dimensionless dipole moment ($c_2^{\mathrm{GBW}} = 1$; in our MV calibration, $I_1 = 3.8137\text{ GeV}^{-2}$, $I_3 = 34.5521\text{ GeV}^{-4}$, $I_5 = 673.26\text{ GeV}^{-6}$, and $c_2^{\mathrm{MV}} = 3.3253$).

Just as in the gluon case~\cite{Iancu:2512.11730}, the large-$b_\perp$ limit and the $x \to 0$ limit do not commute: for any fixed $x \in (0,1)$, Eq.~\eqref{eq:b6_theorem} predicts a strictly positive $+1/b_\perp^6$ power tail whose coefficient vanishes as $x^2$ when $x\to 0$; if one takes $x\to 0$ first, the quark virtuality $M\to 0$ disappears and $\tilde{F}_q^{(0)}$ decays faster than any power of $1/b_\perp^2$ (for GBW, as a pure Gaussian $\tilde{\Psi}_{\mathbb{P}}/x = \frac{\Qs^2}{16\pi^2} e^{-b_\perp^2 \Qs^2/8}$). Moreover, retaining the next order in $K_\perp^2 \ln K_\perp^2$ (Appendix~\ref{app:bspace}) gives the relative subleading correction
\begin{equation}
\frac{\tilde{F}_q^{(0)}(x,b_\perp^2)}{\tilde{F}_{q,\mathrm{asym}}^{(0)}(x,b_\perp^2)}
= 1 + \frac{36}{b_\perp^2}\left[\frac{I_1}{2(1-x)} + \frac{(1-a^2)I_5}{8 I_3}\right] + \mathcal{O}\!\left(b_\perp^{-4}\ln b_\perp\right),
\label{eq:b6_subleading}
\end{equation}
whose coefficient changes sign at $x \simeq 0.8914$ in the MV model; consequently, for all moderate $x \lesssim 0.89$, the numerical Hankel transform approaches the $1/b_\perp^6$ theorem monotonically from above, as confirmed in Fig.~\ref{fig:tree_level}(d) (where the ratio reaches $1.236, 1.218, 1.189, 1.142$ at $\Qs b_\perp = 26$ for $x = 0.30, 0.40, 0.50, 0.60$).

To place Eq.~\eqref{eq:b6_theorem} in the broader landscape of small-$x$ TMD physics, we also derive in Appendix~\ref{app:bspace} the large-$b_\perp$ tail of the \emph{inclusive} small-$x$ sea-quark TMD in the colour-dipole picture~\cite{Marquet:2009ca,Xiao:2017yya}. Expanding its dipole representation at small $K_\perp$ yields $F_{q,\mathrm{inc}}^{(0)}(K_\perp^2) = 2 + I_1 K_\perp^2 \ln K_\perp^2 + \mathcal{O}(K_\perp^4 \ln^2 K_\perp^2)$, whose Fourier transform decays as $\tilde{F}_{q,\mathrm{inc}}^{(0)}(b_\perp^2) \simeq +4 I_1/(\pi b_\perp^4)$ at $b_\perp \gg 1/\Qs$ (verified numerically in Fig.~\ref{fig:bspace_and_ir}(a), where the MV ratio reaches $0.878$ at $\Qs b_\perp = 20$). Combining this result with the inclusive Weizs\"acker-Williams (WW) gluon TMD ($1/b_\perp^2$) and the diffractive gluon DTMD ($1/b_\perp^8$) of Ref.~\cite{Iancu:2512.11730} establishes a clean \textbf{four-step large-$b_\perp$ hierarchy} across small-$x$ TMDs:
\begin{equation}
\underbrace{1/b_\perp^2}_{\text{inclusive WW gluon}}
\,\rightarrow\,
\underbrace{1/b_\perp^4}_{\text{inclusive sea quark}\;(I_1)}
\,\rightarrow\,
\underbrace{1/b_\perp^6}_{\text{diffractive quark}\;(I_3)}
\,\rightarrow\,
\underbrace{1/b_\perp^8}_{\text{diffractive gluon}\;(I_{5,g})}.
\label{eq:b_hierarchy}
\end{equation}
Every step in this ladder reflects an extra power of $K_\perp^2$ in the small-$K_\perp$ non-analyticity. It progresses from logarithmic growth in inclusive WW gluons, to constant saturation with $K_\perp^2 \ln K_\perp^2$ in inclusive sea quarks, to elastic $J_1 K_1$ amplitudes ($K_\perp^4 \ln K_\perp^2$) in diffractive quarks, and finally to elastic $J_2 K_2$ amplitudes ($K_\perp^6 \ln K_\perp^2$) in diffractive gluons. For the quark DTMD, the $+1/b_\perp^6$ fall-off guarantees absolute convergence of Eq.~\eqref{eq:Fq_bspace_sol} for any bounded infrared CSS prescription without introducing a non-perturbative Sudakov cutoff.

\subsection{CSS evolution in the double-logarithmic approximation}
\label{sec:dla}

A third, analytically tractable version of the quark CSS equation is obtained in the double-logarithmic approximation (DLA), where successive soft-gluon emissions are assumed to be strongly ordered in transverse momentum~\cite{Iancu:2512.11730}. Evaluating the $\lvec$-integral in Eq.~\eqref{eq:css_kspace} over its two logarithmic domains---the purely virtual region $\max(K_\perp^2,\mu_0^2) \ll \ell_\perp^2 \ll Q^2$ and the hard-recoil real region $\Qs^2 \ll |\Kvec+\lvec|^2 \ll K_\perp^2$---reduces Eq.~\eqref{eq:css_kspace} to
\begin{align}
\frac{\partial F_q^{\mathrm{DLA}}(x,K_\perp^2,Q^2)}{\partial \ln Q^2}
&= \frac{C_F}{2\pi}\,\Theta(K_\perp,\mu_0)\frac{\alpha_s(K_\perp^2)}{K_\perp^2}
\int_0^{K_\perp^2} \dd\ell_\perp^2\, F_q^{\mathrm{DLA}}(x,\ell_\perp^2,Q^2) \nonumber\\
&\quad - \frac{C_F}{2\pi} \int_{K_\perp^2}^{Q^2} \frac{\dd\ell_\perp^2}{\ell_\perp^2}\,\Theta(\ell_\perp,\mu_0)\,\alpha_s(\ell_\perp^2)\, F_q^{\mathrm{DLA}}(x,K_\perp^2,Q^2) \nonumber\\
&\quad + \Theta(Q,\mu_0)\,\gamma_q \frac{\alpha_s(Q^2) C_F}{\pi}\, F_q^{\mathrm{DLA}}(x,K_\perp^2,Q^2).
\label{eq:css_dla}
\end{align}

To solve Eq.~\eqref{eq:css_dla} in closed form, we introduce the generalised quark DPDF $x\qP(x,K_\perp^2,Q^2)$, defined as $\pi \int_0^{K_\perp^2} \dd\ell_\perp^2\, F_q^{\mathrm{DLA}}(x,\ell_\perp^2,Q^2)$, whose diagonal value $x\qP(x,Q^2) = x\qP(x,Q^2,Q^2)$ is the integrated quark DPDF and whose derivative yields $F_q^{\mathrm{DLA}} = \frac{1}{\pi}\partial_{K_\perp^2} x\qP(x,K_\perp^2,Q^2)$. Integrating Eq.~\eqref{eq:css_dla} over $K_\perp^2$ eliminates the real term altogether and leaves a closed local equation whose solution is
\begin{equation}
x\qP(x,K_\perp^2,Q^2) = x\qP(x,K_\perp^2)\,\exp\!\left[-S_q(K_\perp^2,Q^2)\right],
\end{equation}
with $S_q$ given by Eq.~\eqref{eq:Sudakov_q}. Taking the $Q^2$-derivative of $x\qP(x,Q^2)$ then yields the closed evolution equation
\begin{equation}
\frac{\partial x\qP(x,Q^2)}{\partial \ln Q^2}
= \pi Q^2 F_{q,0}(x,Q^2)
+ \Theta(Q,\mu_0)\,\gamma_q \frac{\alpha_s(Q^2) C_F}{\pi}\, x\qP(x,Q^2).
\label{eq:xq_closed}
\end{equation}
Comparing Eq.~\eqref{eq:xq_closed} directly with the coupled inhomogeneous DGLAP equation~\eqref{eq:dglap_q} immediately confirms the matched boundary condition~\eqref{eq:Fq0_matched}: the virtual term $\gamma_q \frac{\alpha_s C_F}{\pi} x\qP$ matches the $2C_F\gamma_q\delta(1-\xi)$ piece of $P_{qq}(\xi)$, while $\pi Q^2 F_{q,0}$ supplies the tree source plus the real $P_{qq}^{(+)}$ and $P_{qg}$ convolutions. Differentiating $x\qP(x,K_\perp^2) e^{-S_q(K_\perp^2,Q^2)}$ with respect to $K_\perp^2$ and substituting Eq.~\eqref{eq:xq_closed} causes the $\pm\gamma_q$ terms in the prefactor to \emph{cancel identically}, yielding the exact analytic quark DLA solution:
\begin{align}
F_q^{\mathrm{DLA}}(x,K_\perp^2,Q^2)
&= \left[ F_{q,0}(x,K_\perp^2)
+ \Theta(K_\perp,\mu_0)\frac{\alpha_s(K_\perp^2) C_F}{2\pi^2}\,
\frac{x\qP(x,K_\perp^2)}{K_\perp^2}\,\ln\frac{Q^2}{K_\perp^2} \right] \nonumber\\
&\quad \times \exp\!\left[-S_q(K_\perp^2,Q^2)\right].
\label{eq:Fq_dla_sol}
\end{align}
By construction, Eq.~\eqref{eq:Fq_dla_sol} obeys the exact finite-disk area sum rule $\pi \int_0^{Q^2} \dd K_\perp^2\, F_q^{\mathrm{DLA}} = x\qP(x,Q^2)$ for any boundary condition $F_{q,0}$, providing an illuminating analytical benchmark for the $K_\perp$-space and $b_\perp$-space numerical solutions presented next.

\section{Numerical solutions in the MV model}
\label{sec:numerics}

We now turn to the numerical solutions of the coupled DGLAP and CSS equations for the quark DTMD using the MV dipole amplitude~\eqref{eq:MV_model}. Our numerical framework solves the coupled DGLAP system~\eqref{eq:dglap_q}--\eqref{eq:dglap_g} (as well as the single-component quark-only equation $D_q^{\mathrm{solo}}$ obtained by setting $P_{qg}=0$ throughout the evolution) via fourth-order Runge-Kutta (RK4) integration on a 164-point log-Chebyshev $x$-grid and 305-point $\ln Q^2$ grid containing the exact benchmark nodes $x \in \{0.05, 0.10, 0.20, 0.30, 0.50\}$ and $Q \in \{2, 5, 10, 20, 40\}\text{ GeV}$. For $K_\perp$-space CSS evolution we solve the subtracted form~\eqref{eq:css_kspace_split} via composite Gauss-Legendre quadrature split exactly at $\ell_\perp = K_\perp$ and $\ell_\perp = Q$, while for $b_\perp$-space CSS evolution we evaluate Eq.~\eqref{eq:Fq_bspace_sol} with an oscillation-adaptive piecewise Gauss-Legendre inverse Hankel transform split at $b_\perp = c_0/Q$ up to $b_{\max} = 128\text{ GeV}^{-1}$. Across all 20 benchmark combinations of $(x,Q)$ and boundary conditions, the DLA disk-area sum rule is satisfied to within a maximum relative error of $3.82 \times 10^{-5}$.

To disentangle the physical effects of Sudakov resummation from those of coupled collinear evolution, we follow the logical progression of Ref.~\cite{Iancu:2512.11730}: we first examine CSS evolution with purely tree-level boundary conditions, then analyse the coupled DGLAP evolution and the resulting negativity boundary, and finally study the full interplay of coupled DGLAP and CSS across all three representations.

\subsection{CSS solutions with tree-level boundary conditions}
\label{sec:num_tree}

\begin{figure}[t]
\centering
\includegraphics[width=0.96\textwidth]{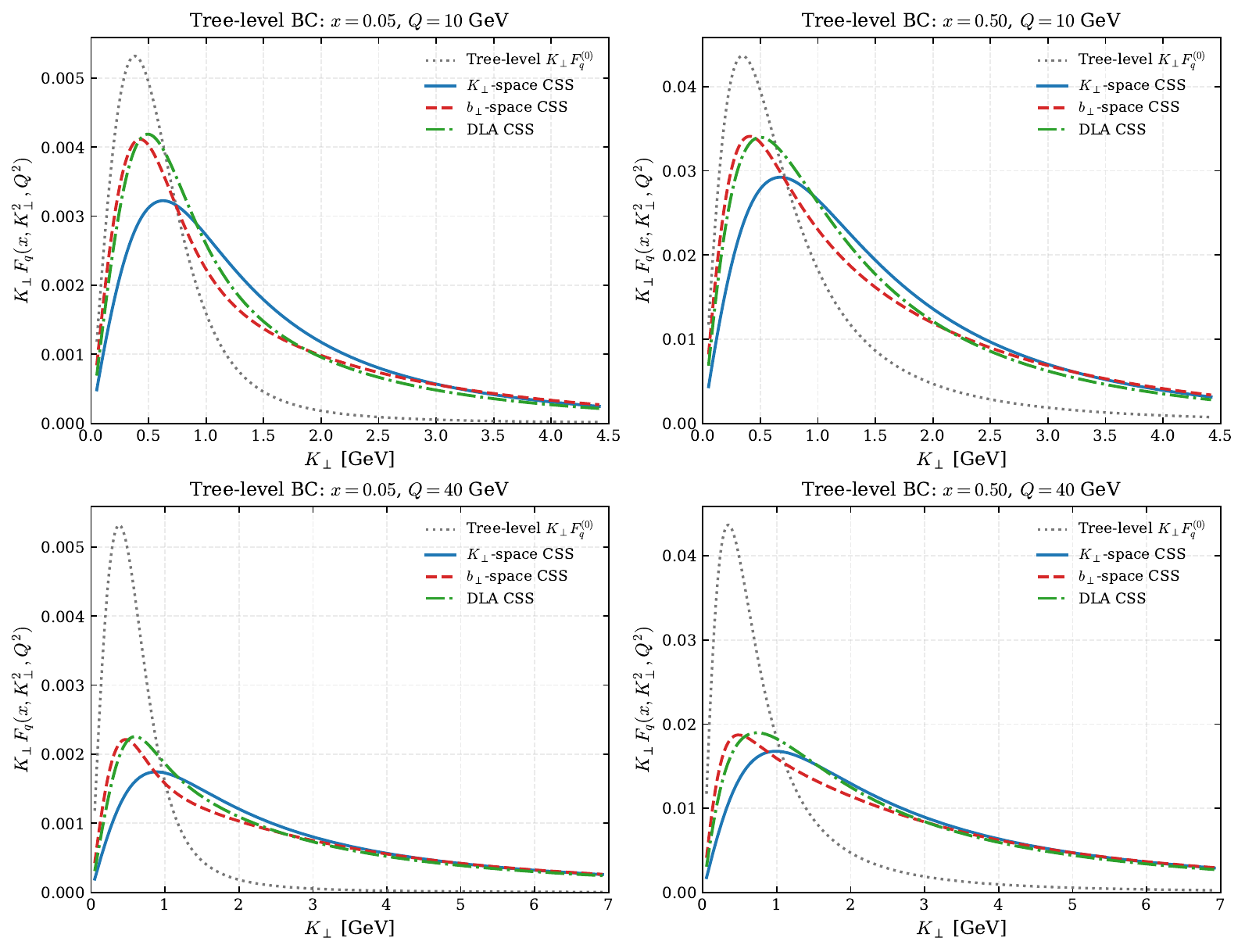}
\caption{Three-way comparison of the radial quark DTMD $K_\perp F_q(x,K_\perp^2,Q^2)$ evolved with tree-level boundary conditions ($F_{q,0} = F_q^{(0)}$, no DGLAP) at $Q = 10\text{ GeV}$ (top) and $Q = 40\text{ GeV}$ (bottom), for $x = 0.05$ (left) and $x = 0.50$ (right). The dotted curves show the unevolved tree-level distribution.}
\label{fig:css_tree}
\end{figure}

Figure~\ref{fig:css_tree} compares the $K_\perp$-space, $b_\perp$-space, and DLA solutions of the quark CSS equation when DGLAP evolution is switched off ($F_{q,0} = F_q^{(0)}$ in $K_\perp$-space, and $x\qP$ replaced by the virtual-only $\gamma_q$-evolved tree DPDF in Eq.~\eqref{eq:bspace_bc}). Just as in the gluon channel, Sudakov radiation depletes the saturation peak around $K_\perp \sim 0.4\text{ GeV}$ and redistributes quarks into a perturbative $1/K_\perp^2$ tail extending to several GeV, with all three representations agreeing closely for $K_\perp \gtrsim 1.5\text{ GeV}$.

A key quantitative contrast with the gluon DTMD emerges in the rate of Sudakov broadening with the hard scale $Q$, quantified by the average transverse momentum $\langle K_\perp \rangle(Q)$ (defined as $\int_0^Q \dd K_\perp\, K_\perp^2 F_q / \int_0^Q \dd K_\perp\, K_\perp F_q$) shown in Fig.~\ref{fig:moments}(a) at $x = 0.10$. In the fixed-coupling DLA limit analysed in Appendix~\ref{app:moments}, $\langle K_\perp \rangle \simeq 2\bar{\alpha}_F Q$ with $\bar{\alpha}_F \equiv \alpha_s C_F/\pi$, whereas the gluon channel scales with $\bar{\alpha}_s = \alpha_s N_c/\pi$. With running coupling, tree-level boundary conditions, and consistent single-logarithmic virtual evolution in both channels ($\gamma_q$-evolved $x\qP^{(0)}$ for quarks and $\beta_0$-evolved $x\gP^{(0)}$ for gluons, preserving unit disk area to $3\times 10^{-5}$), the $C_F/N_c = 4/9$ reduction in cusp radiation yields markedly narrower broadening for quarks than for gluons: at $x = 0.10$, $\langle K_\perp \rangle = 1.59\text{ GeV}$ versus $2.75\text{ GeV}$ at $Q = 10\text{ GeV}$, and $4.54\text{ GeV}$ versus $7.77\text{ GeV}$ at $Q = 40\text{ GeV}$. Turning on coupled DGLAP evolution substantially broadens the quark distribution through the hard $g\to q\bar{q}$ tail, lifting $\langle K_\perp \rangle$ to $3.03\text{ GeV}$ at $Q = 10\text{ GeV}$ and $7.21\text{ GeV}$ at $Q = 40\text{ GeV}$ (still below the tree-BC gluon average at $Q = 40\text{ GeV}$).

\begin{figure}[t]
\centering
\includegraphics[width=0.96\textwidth]{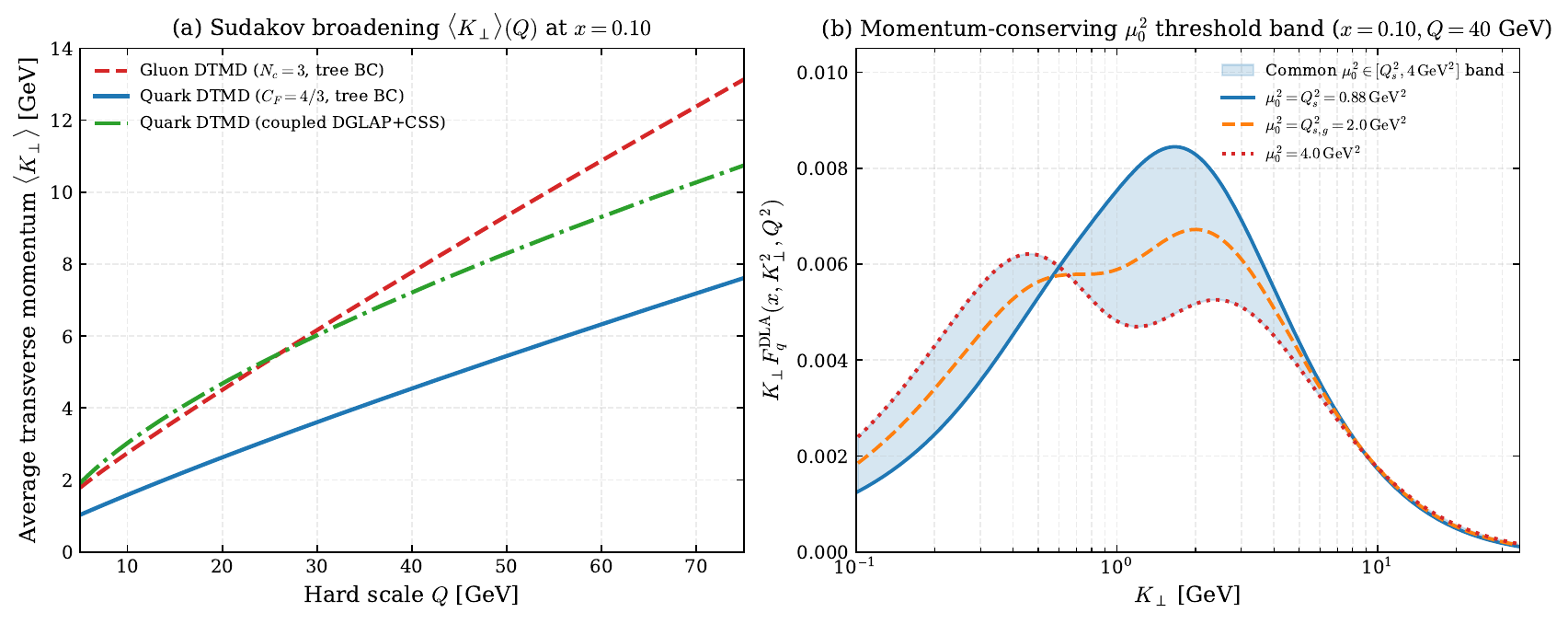}
\caption{(a) Hard-scale evolution of the average transverse momentum $\langle K_\perp \rangle(Q)$ at $x = 0.10$, contrasting quark ($C_F=4/3$) and gluon ($N_c=3$) Sudakov broadening at tree-level BC alongside coupled DGLAP+CSS quark evolution; (b) sensitivity band of the DLA radial distribution at $x = 0.10$, $Q = 40\text{ GeV}$ under momentum-conserving common thresholds $\mu_0^2 \in [\Qs^2, 4.0\text{ GeV}^2]$.}
\label{fig:moments}
\end{figure}

\subsection{Coupled DGLAP evolution and the negativity problem}
\label{sec:num_neg}

\begin{figure}[t]
\centering
\includegraphics[width=0.96\textwidth]{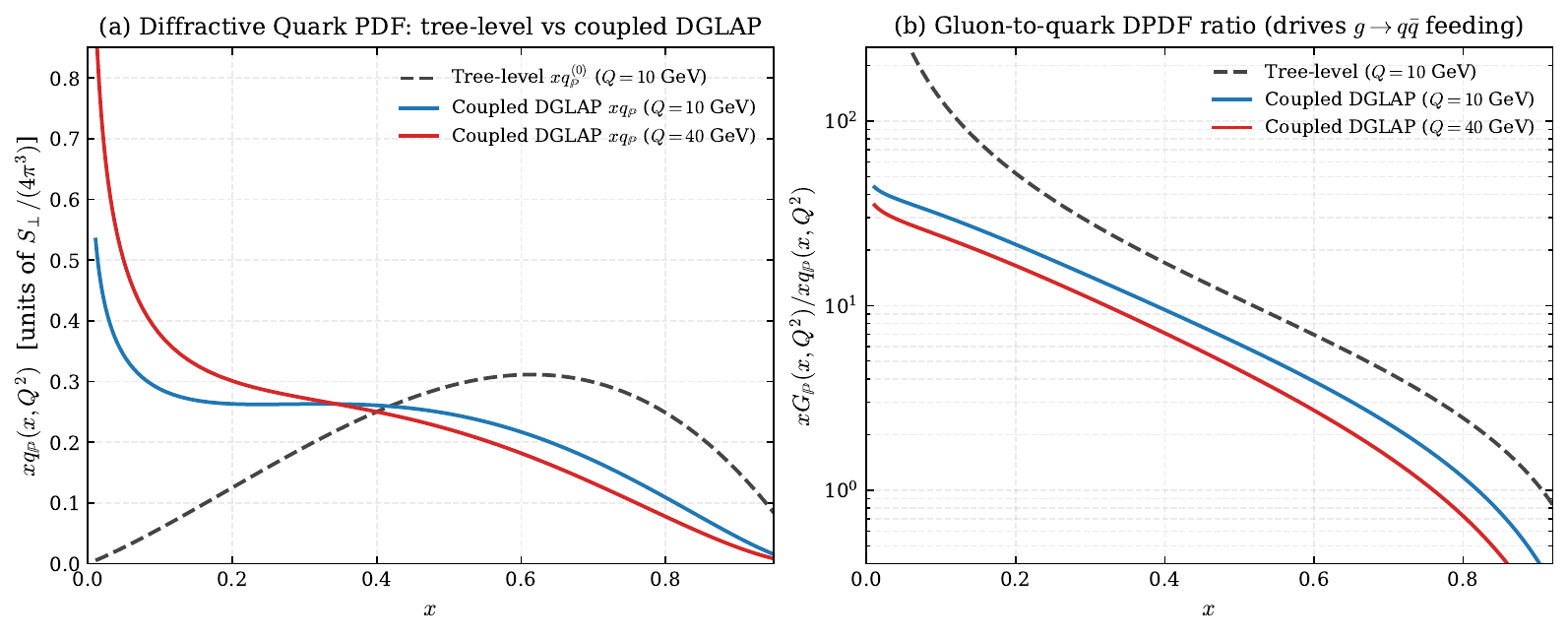}
\caption{Coupled inhomogeneous $q\text{--}g$ DGLAP evolution in the MV model (in units of $S_\perp/(4\pi^3)$): (a) single-flavour quark DPDF $x\qP(x,Q^2)$ at tree level, $Q = 10\text{ GeV}$, and $Q = 40\text{ GeV}$; (b) gluon-to-quark DPDF ratio $x\gP/x\qP$, demonstrating strong gluon dominance across small and moderate $x$.}
\label{fig:dglap}
\end{figure}

We next turn to the coupled inhomogeneous DGLAP evolution~\eqref{eq:dglap_q}--\eqref{eq:dglap_g}, illustrated in Fig.~\ref{fig:dglap} for split thresholds $\mu_{0,q}^2 = \Qs^2$ and $\mu_{0,g}^2 = \Qsg^2$. Because the tree-level quark DPDF vanishes linearly as $x\to 0$ whereas the gluon DPDF approaches a large constant, gluon splitting $g\to q\bar{q}$ drives an order-of-magnitude enhancement of the quark DPDF at small $x$: at $x = 0.05$, $x\qP$ rises from its tree-level value $0.02694$ to $0.34304$ at $Q = 10\text{ GeV}$ (a factor of $12.73$) and to $0.49836$ at $Q = 40\text{ GeV}$ (a factor of $18.46$). At larger momentum fractions ($x = 0.50$), by contrast, collinear radiation depletes the quark distribution from $0.2924$ down to $0.2468$ ($Q = 10\text{ GeV}$) and $0.2212$ ($Q = 40\text{ GeV}$). As shown in Fig.~\ref{fig:dglap}(b), the Pomeron remains strongly gluon-dominated throughout the small- and moderate-$x$ domain, with $x\gP/x\qP = 36.62$ at $x=0.05, Q=10\text{ GeV}$ and still $4.48$ at $x=0.50, Q=40\text{ GeV}$.

This strong gluon dominance has dramatic consequences for the negativity problem of the CSS boundary condition $F_{q,0}(x,K_\perp^2)$. Using Eqs.~\eqref{eq:dglap_q} and~\eqref{eq:xq_closed}, the boundary function~\eqref{eq:Fq0_matched} can be rewritten identically as
\begin{equation}
F_{q,0}(x,K_\perp^2)
= \frac{1}{\pi}\frac{\partial x\qP(x,K_\perp^2)}{\partial K_\perp^2}
- \gamma_q \frac{\alpha_s(K_\perp^2) C_F}{\pi^2}\,\frac{x\qP(x,K_\perp^2)}{K_\perp^2 + \mu_{0,q}^2}.
\label{eq:Fq0_deriv}
\end{equation}
Just as in the gluon case~\cite{Iancu:2512.11730}, whenever $x$ and $K_\perp$ are large enough that DGLAP evolution depletes $x\qP(x,K_\perp^2)$ with increasing $K_\perp^2$, the first term turns negative and is reinforced by the manifestly negative virtual term $-\gamma_q$, forcing $F_{q,0}(x,K_\perp^2) < 0$. Near the hard edge $K_\perp \to Q$, where the positive Sudakov logarithm $\ln(Q^2/K_\perp^2)$ in Eq.~\eqref{eq:Fq_dla_sol} vanishes, the sign of $F_q(x,K_\perp^2,Q^2)$ is controlled directly by $F_{q,0}(x,K_\perp^2)$.

\begin{figure}[t]
\centering
\includegraphics[width=0.96\textwidth]{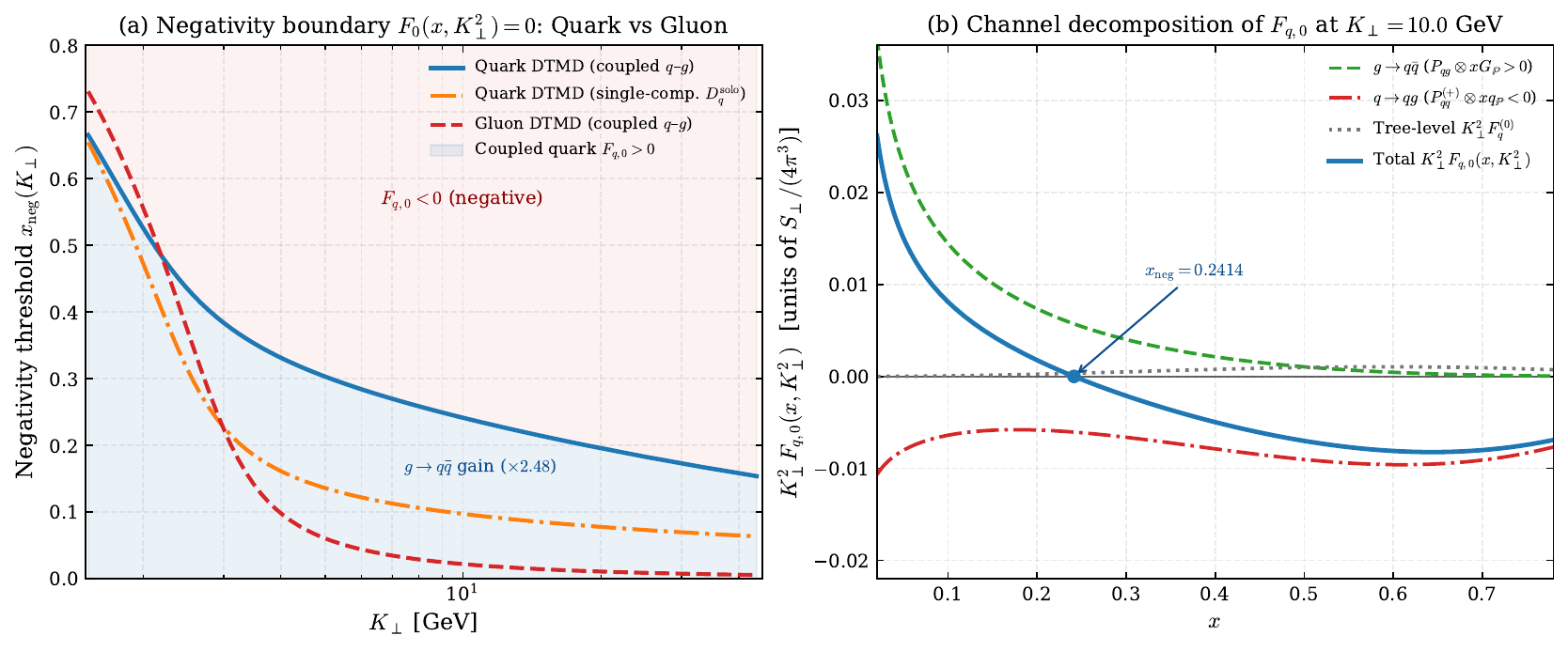}
\caption{(a) Strict positive-to-negative boundary $x_{\mathrm{neg}}(K_\perp)$ on $0.001 \le x < 1$ comparing the coupled quark DTMD (solid blue), single-component quark evolution $D_q^{\mathrm{solo}}$ (dash-dotted orange), and coupled gluon DTMD (dashed red); (b) channel decomposition of $K_\perp^2 F_{q,0}(x,K_\perp^2)$ at $K_\perp = 10.0\text{ GeV}$, illustrating how the strictly positive $P_{qg} \otimes x\gP$ feeding lifts the total boundary condition above zero up to $x_{\mathrm{neg}} = 0.2414$.}
\label{fig:negativity}
\end{figure}

Figure~\ref{fig:negativity} maps the resulting negativity phase diagram $x_{\mathrm{neg}}(K_\perp)$ of the boundary function $F_{q,0}(x,K_\perp^2)$---defined strictly as the first positive-to-negative zero crossing on the interior domain $0.001 \le x < 1$---and separates two distinct physical effects that must not be conflated. First, to isolate the dynamical effect of $g\to q\bar{q}$ feeding, we compare the full coupled quark solution against the single-component quark evolution $D_q^{\mathrm{solo}}$ in which $P_{qg}$ is turned off from the outset of the DGLAP evolution. In the split-threshold MV baseline at $K_\perp = 10\text{ GeV}$, $D_q^{\mathrm{solo}}$ turns negative at $x_{\mathrm{neg}} = 0.0972$ (and at $0.0649$ for $K_\perp = 40\text{ GeV}$); restoring coupled $g\to q\bar{q}$ feeding raises the quark threshold to $x_{\mathrm{neg}} = 0.2414$ ($0.1583$ at $K_\perp = 40\text{ GeV}$), a net stabilisation factor of $2.48$ (and $2.44$ at $40\text{ GeV}$; under a common threshold $\mu_0^2 = 2\text{ GeV}^2$ at $K_\perp = 10\text{ GeV}$, the corresponding factor is $0.2592/0.1145 \simeq 2.26$). By contrast, merely dropping $P_{qg}$ \emph{a posteriori} from the already-coupled $x\qP$ (shown as the dashed red curve in Fig.~\ref{fig:negativity}(b)) is negative everywhere for $K_\perp \ge 5\text{ GeV}$; while useful to visualise the instantaneous sign cancellation at fixed $x\qP$, it should not be confused with single-component evolution.

Second, comparing the coupled quark DTMD against the coupled gluon DTMD reveals an even larger contrast across the perturbative domain $K_\perp \ge 5\text{ GeV}$. Because $x\gP(x) \propto (1-x)^2$ falls steeply with $x$ while the reverse $q\to qg$ feeding $2N_f P_{gq}\otimes x\qP$ is suppressed by $x\qP/x\gP \ll 1$, the coupled gluon boundary condition turns negative already at $x_{\mathrm{neg}} = 0.0219$ ($K_\perp = 10\text{ GeV}$) and $0.0060$ ($K_\perp = 40\text{ GeV}$). Thus at $K_\perp = 10\text{ GeV}$ the coupled quark positivity domain extends \textbf{11.0 times} further in $x$ than the gluon domain (whereas near saturation, at $K_\perp = 2\text{ GeV}$, the quark threshold $0.5263$ lies slightly below the gluon value $0.5567$).

As explained in Ref.~\cite{Iancu:2512.11730}, this negativity is not a breakdown of QCD, but an artefact of separating the DGLAP and CSS logarithms from an originally positive-definite NLO expression by expanding in $\xi_0 \equiv K_\perp/Q \ll 1$. Before expanding in $\xi_0$, the unregularised real-emission NLO contribution to the quark DTMD reads
\begin{align}
\Delta F_q^{\mathrm{unreg}}(x,K_\perp^2,Q^2)
&\equiv \Theta\!\left(\frac{1}{1+\xi_0} - x\right)\Theta(K_\perp,\mu_0)\frac{\alpha_s(K_\perp^2)}{2\pi^2 K_\perp^2} \nonumber\\
&\quad \times \int_x^{\frac{1}{1+\xi_0}} \dd\xi \left[
C_F \frac{1+\xi^2}{1-\xi}\,\frac{x}{\xi}\qP\!\left(\frac{x}{\xi},K_\perp^2\right)
+ P_{qg}(\xi)\,\frac{x}{\xi}\gP\!\left(\frac{x}{\xi},K_\perp^2\right) \right],
\label{eq:dlaplus}
\end{align}
which is non-negative for all $K_\perp < Q$ (vanishing when the upper limit falls below $x$, in which case only the positive tree-level term remains). Expanding Eq.~\eqref{eq:dlaplus} to leading order in $\xi_0$ reproduces precisely the sum of the DGLAP piece of $F_{q,0}$ and the Sudakov logarithm $\ln(Q^2/K_\perp^2)$ inside the DLA prefactor~\eqref{eq:Fq_dla_sol}. The negativity therefore signals the breakdown of the leading-power $K_\perp \ll Q$ expansion when $K_\perp$ becomes a sizeable fraction of $Q$, where fixed-order power-suppressed corrections (the $Y$-term) must be reinstated.

\subsection{Interplay of CSS and coupled DGLAP evolutions}
\label{sec:num_css_dglap}

\begin{figure}[t]
\centering
\includegraphics[width=0.96\textwidth]{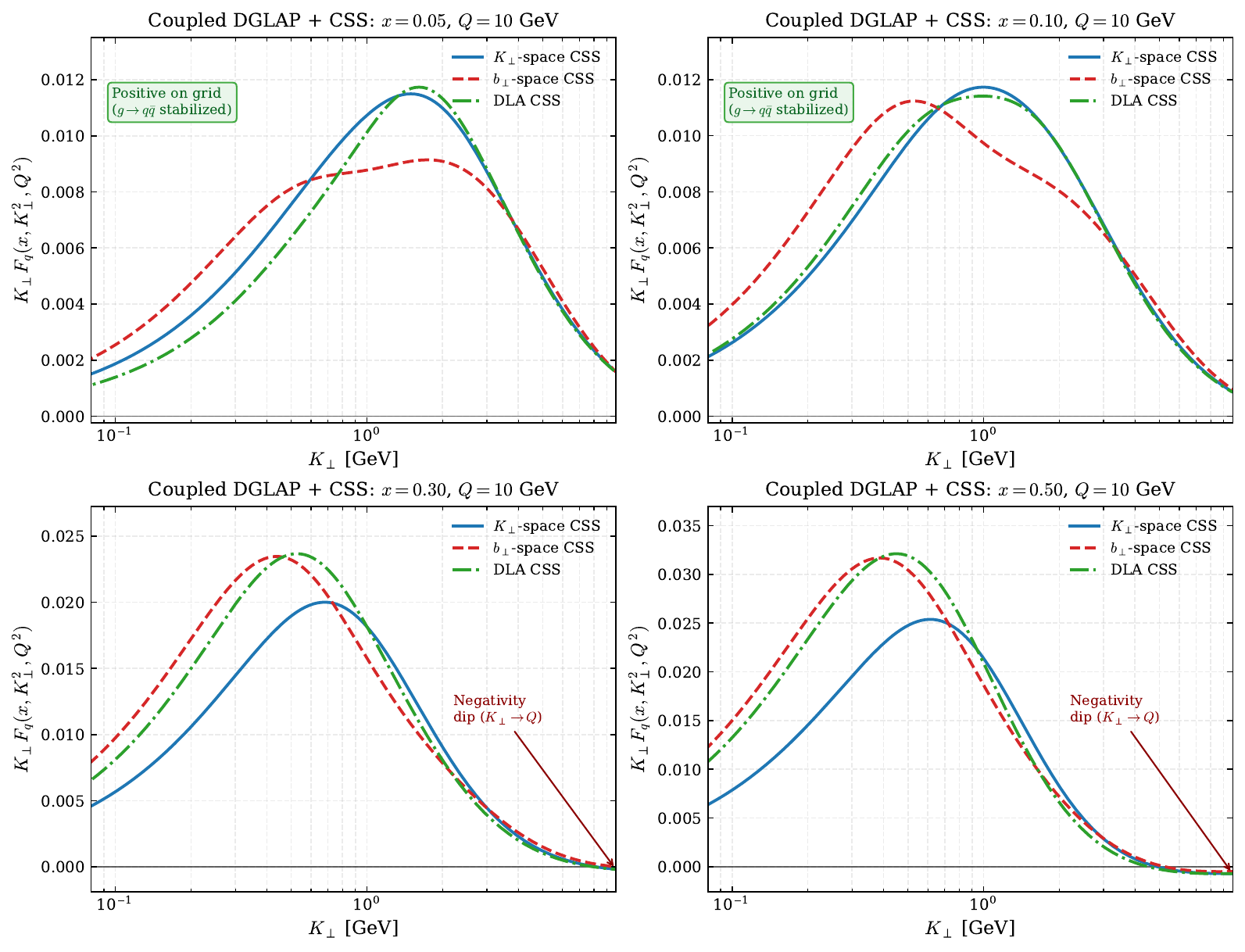}
\caption{Radial quark DTMD $K_\perp F_q(x,K_\perp^2,Q^2)$ with coupled DGLAP boundary conditions at $Q = 10\text{ GeV}$ across the $K_\perp$-space (solid blue), $b_\perp$-space (dashed red), and DLA (dash-dotted green) CSS formulations.}
\label{fig:css_dglap_Q10}
\end{figure}

\begin{figure}[t]
\centering
\includegraphics[width=0.96\textwidth]{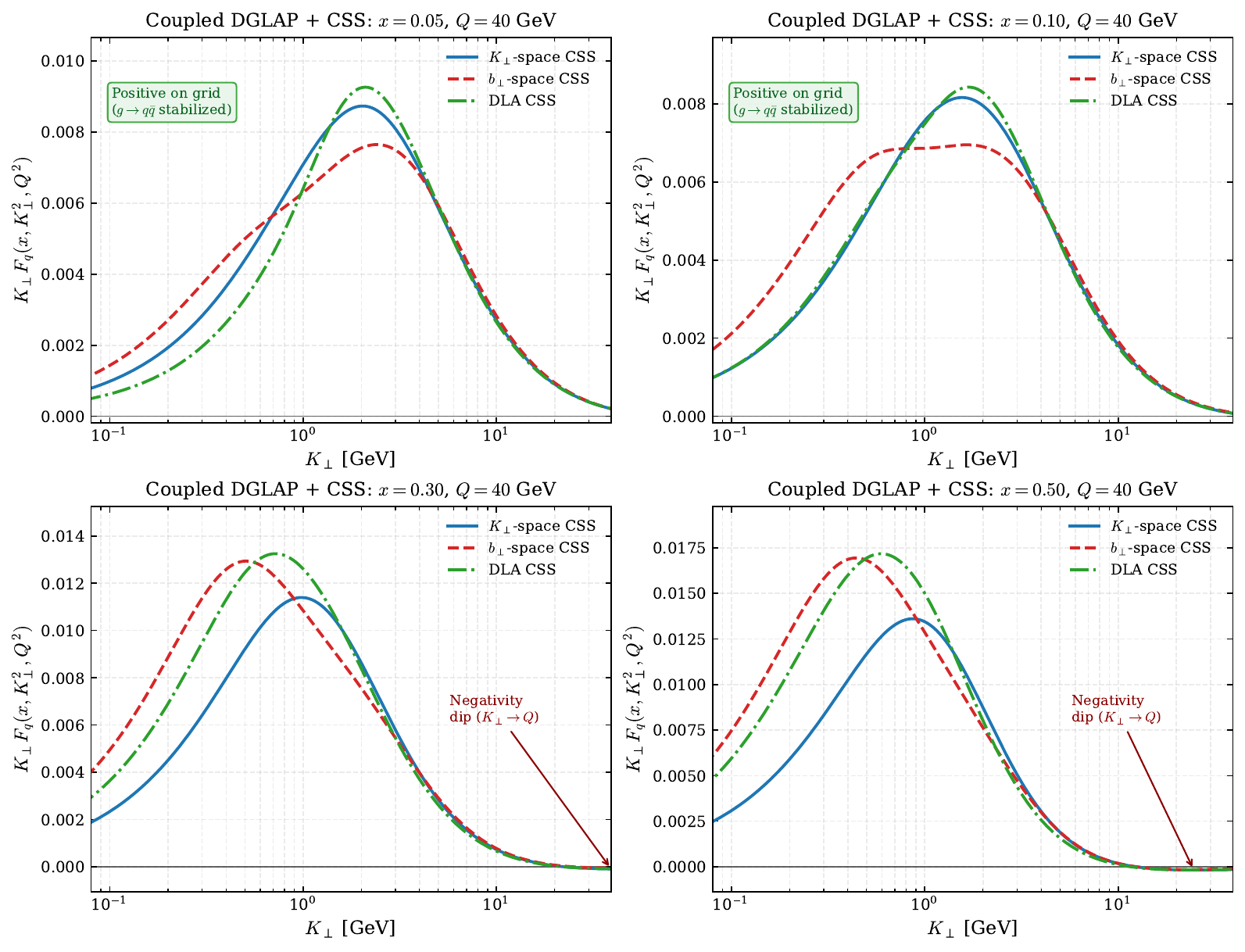}
\caption{Same as Fig.~\ref{fig:css_dglap_Q10} at $Q = 40\text{ GeV}$.}
\label{fig:css_dglap_Q40}
\end{figure}

Figures~\ref{fig:css_dglap_Q10} and~\ref{fig:css_dglap_Q40} present our main MV-model results combining coupled DGLAP evolution with all three versions of the quark CSS equation at $Q = 10\text{ GeV}$ and $Q = 40\text{ GeV}$. Two regimes stand out clearly. At small $x$ ($x = 0.05, 0.10$), intense $g\to q\bar{q}$ feeding shifts the radial peak out to $K_\perp^{\mathrm{pk}} \simeq 1.5\text{--}2.4\text{ GeV}$, and all three CSS formulations remain strictly positive over the entire sampled domain $K_\perp < Q$. At moderate and large $x$ ($x \ge 0.20$ at $Q = 40\text{ GeV}$, or $x \ge 0.30$ at $Q = 10\text{ GeV}$), hard-tail negativity sets in as $K_\perp$ approaches $Q$. Importantly, even though the $b_\perp$-space boundary condition~\eqref{eq:bspace_bc} is positive definite, the inverse Fourier transform~\eqref{eq:Fq_bspace_sol} also turns negative near $K_\perp \to Q$ (for example, at $x = 0.20, Q = 40\text{ GeV}$, our oscillation-adaptive inverse Hankel transform resolves a zero crossing at $K_0 \simeq 39.10\text{ GeV}$ with $\min F_q^{(b)} = -6.65\times 10^{-8}$), because at $K_\perp \gg \Qs$ the inverse Hankel transform effectively acts as a derivative $\partial/\partial K_\perp^2$ on $x\qP(x,K_\perp^2) e^{-S_q}$. We have also checked the normalised finite-disk area $\mathcal{I} \equiv \pi \int_0^{Q^2} F_q\,\dd K_\perp^2 / x\qP(x,Q^2)$ across all kinematics: while DLA enforces $\mathcal{I} = 1.000$ identically, non-local recoil and infrared kernel differences produce up to a $\sim 7\%$ spread between $K_\perp$-space ($\mathcal{I} = 0.966$) and $b_\perp$-space ($\mathcal{I} = 1.037$) at $x = 0.50, Q = 40\text{ GeV}$.

\begin{figure}[t]
\centering
\includegraphics[width=0.96\textwidth]{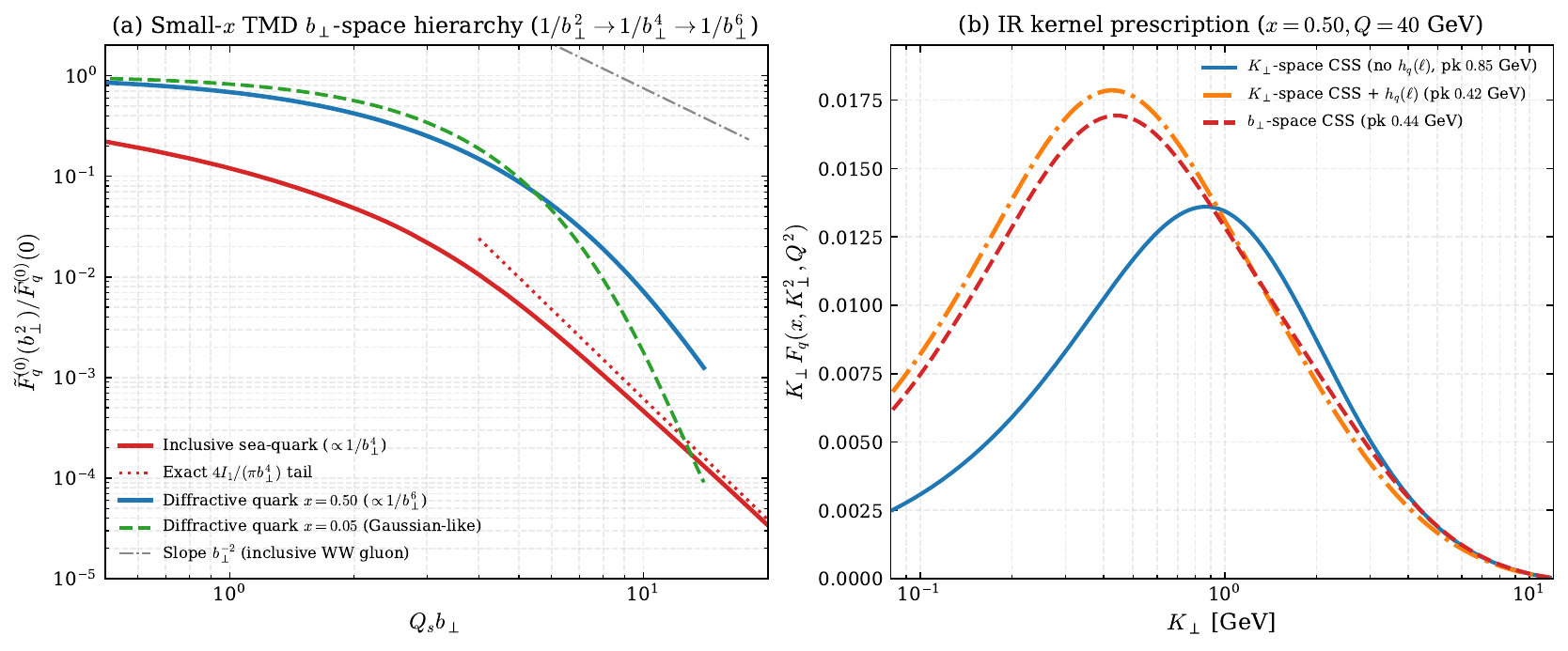}
\caption{(a) Four-step small-$x$ TMD large-$b_\perp$ hierarchy~\eqref{eq:b_hierarchy} in the MV model, verifying the exact $+4I_1/(\pi b_\perp^4)$ tail of the inclusive sea-quark TMD between the $1/b_\perp^2$ WW gluon slope and the $1/b_\perp^6$ diffractive quark DTMD; (b) resolution of the $K_\perp$- versus $b_\perp$-space peak shift at $x = 0.50, Q = 40\text{ GeV}$ upon inserting the smooth infrared factor $h_q(\ell_\perp)$ into the $K_\perp$-space kernel.}
\label{fig:bspace_and_ir}
\end{figure}

A notable feature of Figs.~\ref{fig:css_dglap_Q10}--\ref{fig:css_dglap_Q40} is that at $x \ge 0.20$ the standard $K_\perp$-space radial peak sits nearly a factor of two above the $b_\perp$-space peak (e.g.\ $0.85\text{ GeV}$ versus $0.44\text{ GeV}$ at $x = 0.50, Q = 40\text{ GeV}$). Figure~\ref{fig:bspace_and_ir}(b) shows that the dominant part of this shift at $x \ge 0.20$ has a simple infrared origin: inserting the same smooth infrared regulator $h_q(\ell_\perp) = \ell_\perp^2/(\ell_\perp^2 + \mu_{0,q}^2)$ that enters the $b_\perp$-space Sudakov integrand~\eqref{eq:Sudakov_q} into the $K_\perp$-space kernel~\eqref{eq:css_kspace} pulls the $K_\perp$-space peak at $x = 0.50, Q = 40\text{ GeV}$ down from $0.85\text{ GeV}$ to $0.42\text{ GeV}$. Across all six benchmark points with $x \ge 0.20$, continuous peak finding leaves only a $0.5\%\text{--}6.2\%$ residual difference between the $K_\perp + h_q$ and $b_\perp$-space peaks (whereas at very small $x = 0.05, Q = 40\text{ GeV}$, adding $h_q$ shifts the peak from $2.02$ to $1.80\text{ GeV}$, slightly further from the $b_\perp$-space value $2.43\text{ GeV}$, indicating that recoil and boundary differences still contribute at small $x$).

\begin{figure}[t]
\centering
\includegraphics[width=0.96\textwidth]{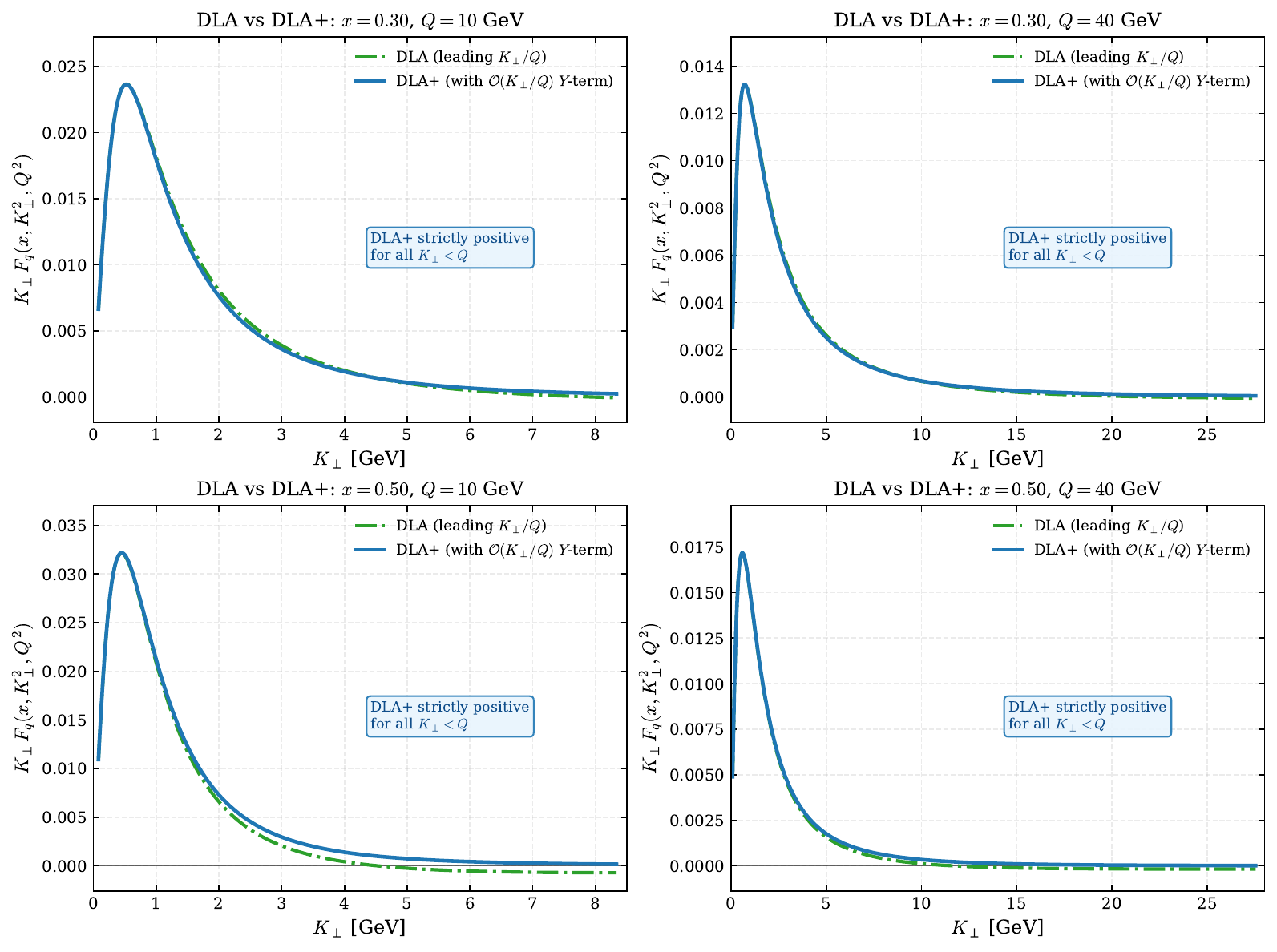}
\caption{Comparison of the coupled quark DLA solution~\eqref{eq:Fq_dla_sol} and the coupled DLA+ prescription (retaining $\mathcal{O}(K_\perp/Q)$ $Y$-term corrections via Eq.~\eqref{eq:dlaplus}) at $x = 0.30, 0.50$ and $Q = 10, 40\text{ GeV}$. Positivity is restored everywhere for $K_\perp < Q$.}
\label{fig:dlaplus}
\end{figure}

Finally, to illustrate the sensitivity of the hard-edge negativity to power-suppressed $\mathcal{O}(K_\perp/Q)$ terms, we define the coupled quark \textbf{DLA+} distribution by replacing the expanded prefactor in Eq.~\eqref{eq:Fq_dla_sol} with the unregularised non-negative integral~\eqref{eq:dlaplus}, setting $F_q^{\mathrm{DLA}+} \equiv [F_q^{(0)} + \Delta F_q^{\mathrm{unreg}}]\,e^{-S_q}$. As shown in Fig.~\ref{fig:dlaplus}, DLA+ agrees closely with DLA across the bulk peak while remaining strictly positive for all $K_\perp < Q$, even at $x = 0.50$. Following Ref.~\cite{Iancu:2512.11730}, we emphasise that DLA+ is a pedagogical diagnostic rather than a systematic NLO resummation: other $\mathcal{O}(K_\perp/Q)$ contributions from the hard factor, jet definition, and non-singular splitting cutoffs are not uniquely fixed within this approximation.

\section{Small-\texorpdfstring{$\xP$}{x\_P} ciBK evolution, rapidity-gap ratio, and kinematic reach}
\label{sec:cibk}

In the preceding section, as in Ref.~\cite{Iancu:2512.11730}, we froze the dipole scattering amplitude to its MV initial condition, which is appropriate when the rapidity gap is moderate ($\alpha_s \YP \ll 1$). At higher energies, diffractive events can span several units of rapidity gap $\Delta\YP = \YP - Y_0$, making high-energy evolution of the Pomeron essential. In this section we couple collinearly improved BK (ciBK) evolution directly to our DGLAP+CSS framework, examine the behaviour of the rapidity-gap ratio $\mathcal{R}_Y(K_\perp)$ at hard-scale benchmarks $Q = 10$ and $40\text{ GeV}$, and establish the kinematic requirements for experimental access at the EIC and LHeC.

\subsection{Collinearly improved BK evolution and robustness of the \texorpdfstring{$1/b_\perp^6$}{1/b\_perp\^{}6} theorem}
\label{sec:cibk_evol}

To evolve the fundamental dipole scattering amplitude $T(r,Y)$ over the rapidity gap $Y = \YP - Y_0$, we solve the collinearly improved Balitsky-Kovchegov equation with running coupling and single-logarithmic resummation~\cite{Iancu:2015vea,Iancu:2015joa,Hauksson:2024bvv}:
\begin{align}
\frac{\partial T(r,Y)}{\partial Y}
&= \int \frac{\dd^2\zvec}{2\pi}\,\mathcal{K}_{\mathrm{ciBK}}(r,z,z')\,\bar{\alpha}_s(r_{\min})\,
\frac{r^2}{z^2 z'^2} \nonumber\\
&\quad \times \left[T(z,Y) + T(z',Y) - T(r,Y) - T(z,Y)T(z',Y)\right],
\label{eq:cibk}
\end{align}
where $z' = |\rvec - \zvec|$, $r_{\min} = \min(r,z,z')$, $\bar{\alpha}_s(r_{\min}) = (N_c/\pi)\,\alpha_s(4C^2/r_{\min}^2)$, and the collinear resummation kernel reads
\begin{align}
\mathcal{K}_{\mathrm{ciBK}}(r,z,z')
&= \left[\frac{\min(r^2,z^2,z'^2)}{\max(r^2,\min(z^2,z'^2))}\right]^{\bar{\alpha}_s A_1}
\frac{2 J_1\!\left(2\sqrt{\bar{\alpha}_s\,\rho_+^2}\right)}{2\sqrt{\bar{\alpha}_s\,\rho_+^2}}, \nonumber\\
A_1 &= \frac{11}{12}, \qquad
\rho_+^2 = \max\!\left[\ln\frac{z^2}{r^2}\ln\frac{z'^2}{r^2},\, 0\right].
\label{eq:cibk_kernel}
\end{align}
We compare two running-coupling scale choices: the parameter-free benchmark $C^2 = 1$, for which $\Qs^2(\Delta\YP=3) = 1.917\text{ GeV}^2$ and $\Qsg^2(\Delta\YP=3) = 4.897\text{ GeV}^2$, and a model reference scale $C^2 = 6.5$ (motivated by the $C_\alpha^2 \simeq 6.7$ scale found in HERA proton fits~\cite{Iancu:2015joa}), which slows the evolution speed to yield $\Qs^2(\Delta\YP=3) = 1.608\text{ GeV}^2$ and $\Qsg^2(\Delta\YP=3) = 4.121\text{ GeV}^2$ (close to the $1.5$ and $3.9\text{ GeV}^2$ benchmarks of Ref.~\cite{Hauksson:2024bvv}).

\begin{figure}[t]
\centering
\includegraphics[width=0.96\textwidth]{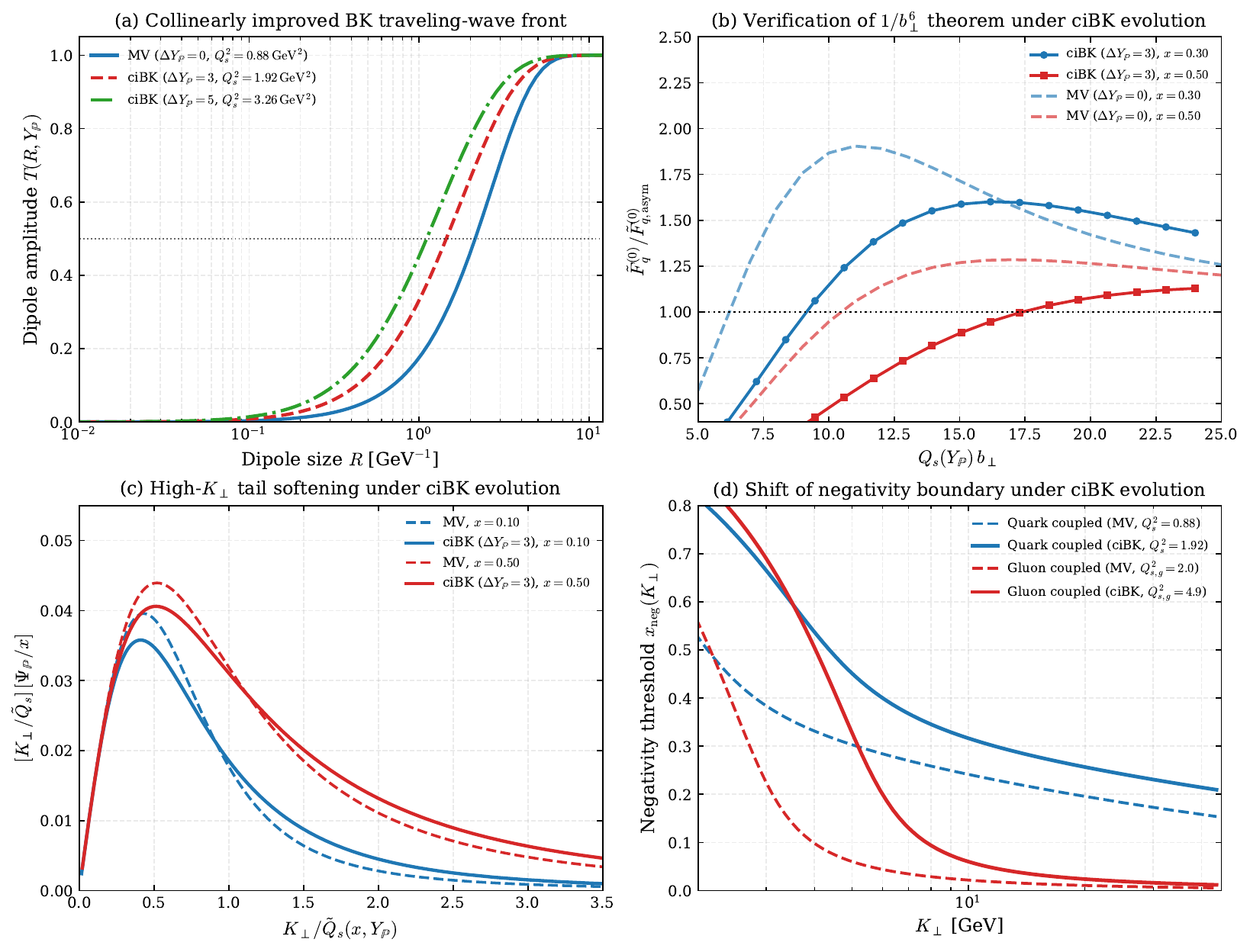}
\caption{Impact of collinearly improved BK evolution ($C^2 = 1$): (a) dipole travelling wave $T(R,\YP)$ at $\Delta\YP = 0, 3, 5$; (b) verification of the exact $1/b_\perp^6$ asymptotic theorem~\eqref{eq:b6_theorem} for ciBK ($\Delta\YP=3$) versus MV; (c) softening of the high-$K_\perp$ tree-level tail due to the BFKL anomalous dimension; (d) upward shift of the negativity boundary $x_{\mathrm{neg}}(K_\perp)$ under ciBK evolution.}
\label{fig:cibk}
\end{figure}

Figure~\ref{fig:cibk} illustrates the four main physical consequences of ciBK evolution. First, the dipole amplitude propagates smoothly as a travelling wave toward smaller dipole sizes, raising $\Qs(\YP)$ (panel a). Second, because $S(R,\YP) = 1 - T(R,\YP)$ still decays faster than any inverse power of $R$ at $R \gg 1/\Qs(\YP)$, the third dipole moment $I_3$ remains finite ($I_3^{\mathrm{BK}} = 18.974\text{ GeV}^{-4}$, $c_2^{\mathrm{BK}} = 8.711$ for $C^2=1, \Delta\YP=3$) and our exact $+1/b_\perp^6$ asymptotic theorem~\eqref{eq:b6_theorem} remains intact under high-energy evolution, with the numerical ratio reaching $1.129$ at $\Qs b_\perp = 24, x=0.50$ (panel b). Third, the BFKL anomalous dimension $\gamma < 1$ softens the large-$K_\perp$ tree-level tail from $1/K_\perp^4$ toward $1/K_\perp^{4\gamma}$ (panel c). Fourth, the negativity boundary $x_{\mathrm{neg}}(K_\perp)$ shifts upward across the perturbative domain (panel d): at $K_\perp = 10\text{ GeV}$, $x_{\mathrm{neg}}$ rises by $+31.1\%$ from $0.2414$ to $0.3164$ in the $C^2=1$ split-threshold setup, and by $+25.8\%$ from $0.2592$ to $0.3260$ in the $C^2=6.5$ common-threshold baseline, because a larger $\Qs^2(\YP)$ shortens the DGLAP evolution lever arm $\ln(K_\perp^2/\Qs^2)$ while strengthening the positive tree-level source.

\subsection{Diffractive SIDIS benchmarks, kinematic reach, and the rapidity-gap ratio \texorpdfstring{$\mathcal{R}_Y$}{R\_Y}}
\label{sec:eic_pheno}

\begin{figure}[tp]
\centering
\includegraphics[width=0.96\textwidth]{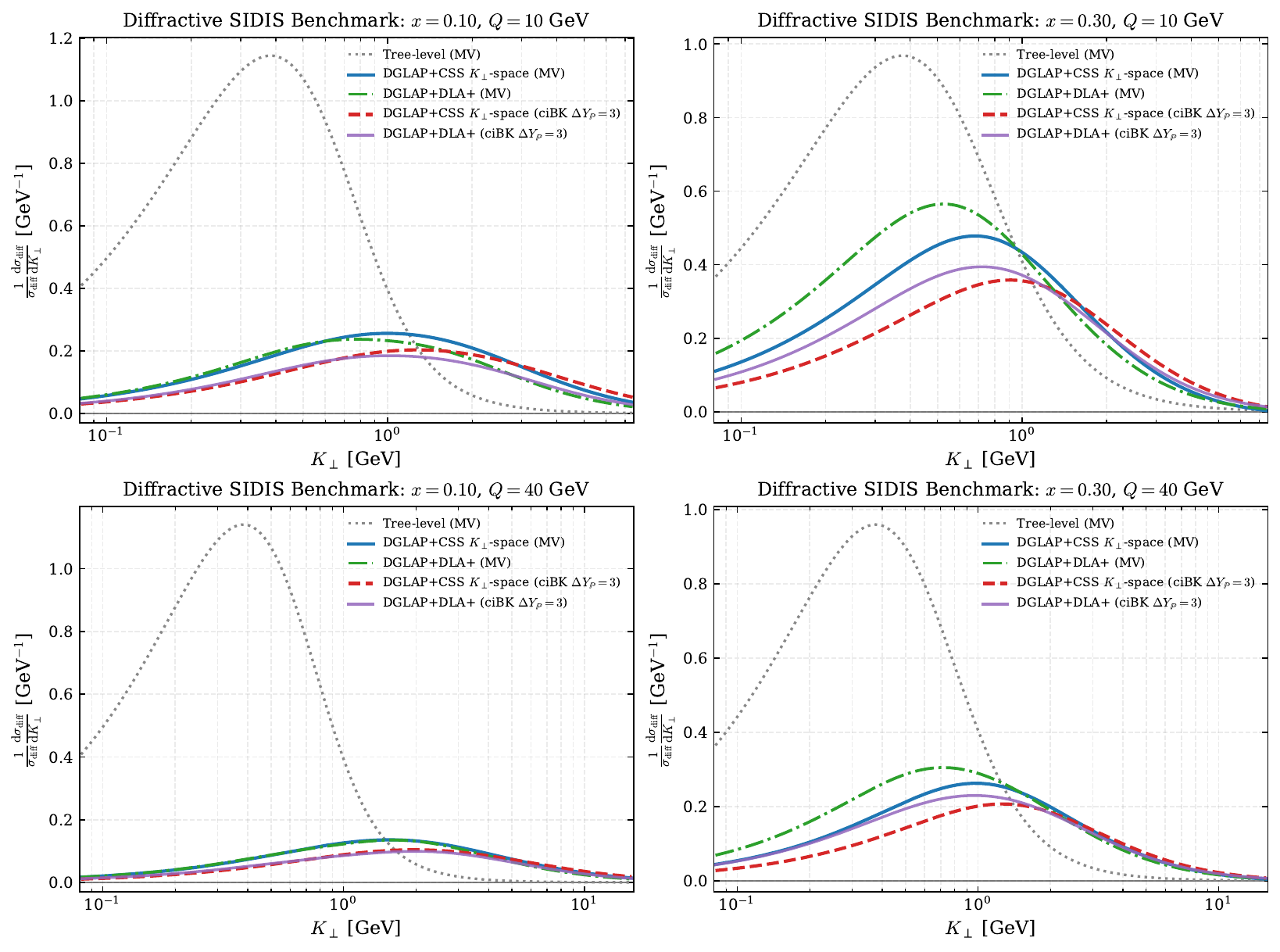}
\caption{Collinearly normalised diffractive SIDIS transverse-momentum spectra~\eqref{eq:norm_sidis} at hard-scale benchmarks $Q = 10\text{ GeV}$ (top) and $Q = 40\text{ GeV}$ (bottom) for $x = 0.10$ (left) and $x = 0.30$ (right), comparing tree-level MV, coupled DGLAP+CSS ($K_\perp$-space), and DLA+ for both MV ($\Delta\YP=0$) and ciBK ($\Delta\YP=3, C^2=1$).}
\label{fig:eic_sidis}
\end{figure}

To eliminate overall nuclear-area ($S_\perp$), electromagnetic, and flavour-sum prefactors, we define the collinearly normalised diffractive SIDIS transverse-momentum spectrum at fixed $(x,\xP,Q)$:
\begin{equation}
\frac{1}{\sigma_{\mathrm{diff}}}\frac{\dd\sigma_{\mathrm{diff}}}{\dd K_\perp}
= \frac{2\pi\, K_\perp\, F_q(x,\xP,K_\perp^2,Q^2)}{x\qP(x,\xP,Q^2)},
\label{eq:norm_sidis}
\end{equation}
where the denominator is the collinear quark DPDF $x\qP(x,\xP,Q^2)$ (note that because only DLA satisfies the finite-disk area relation identically, normalising each spectrum instead to its own integral over a measurement window $W = [K_{\min}, Q]$ shifts the $b_\perp$-space ratio by $\sim 2\text{--}4\%$, as quantified below). Figure~\ref{fig:eic_sidis} displays this spectrum at two theoretical hard-scale benchmarks, $Q = 10\text{ GeV}$ and $Q = 40\text{ GeV}$. Coupled DGLAP+CSS evolution suppresses the tree-level MV peak height by a factor of $2.0\text{--}8.4$ across the four panels and shifts the peak from $K_\perp \sim 0.4\text{ GeV}$ out to $0.7\text{--}2.7\text{ GeV}$, while ciBK evolution ($\Delta\YP = 3, C^2 = 1$) enhances the integrated quark DPDF yield by a factor of $1.72\text{--}2.59$ (e.g.\ raising $x\qP$ from $0.343$ to $0.589$ at $x=0.05, Q=10\text{ GeV}$ and from $0.221$ to $0.573$ at $x=0.50, Q=40\text{ GeV}$) and pushes the radial peaks rightward by $30\%\text{--}40\%$.

\begin{figure}[tp]
\centering
\includegraphics[width=0.96\textwidth]{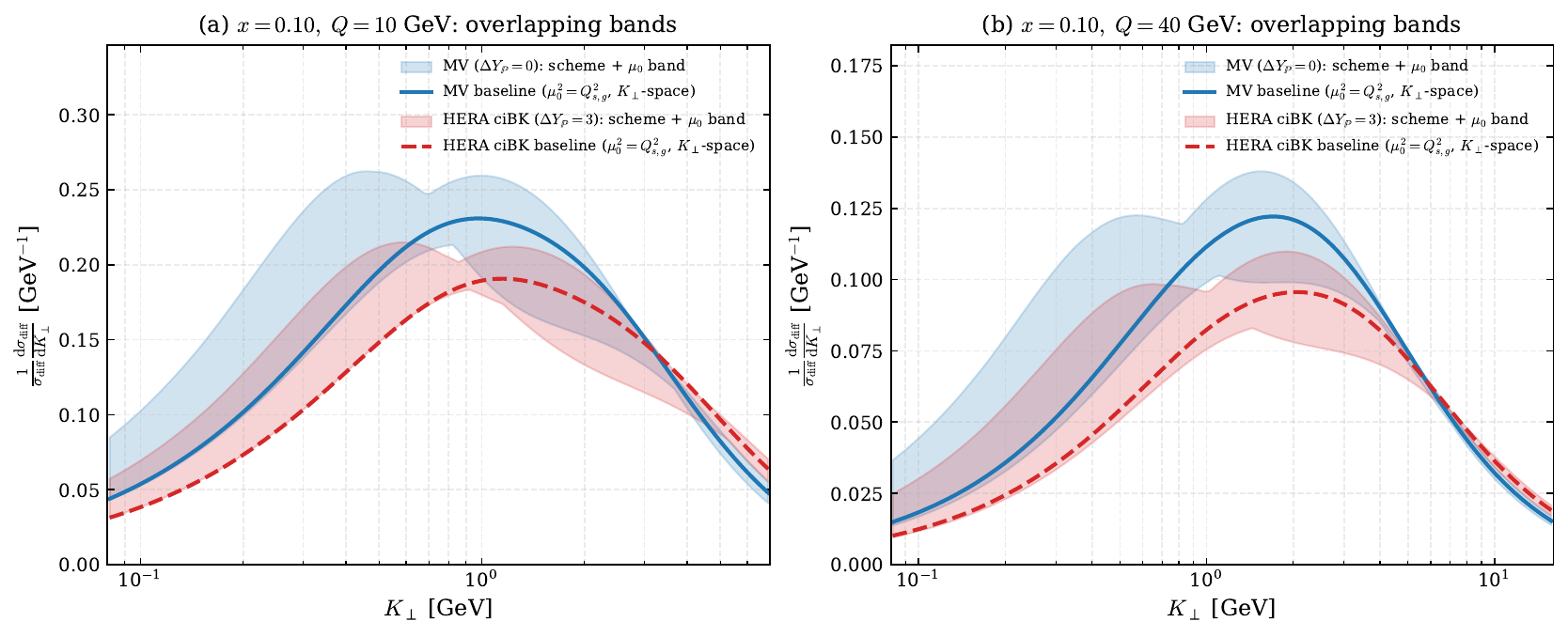}
\caption{Absolute normalised diffractive SIDIS spectra~\eqref{eq:norm_sidis} in the momentum-conserving common-threshold baseline ($\mu_0^2 = \Qsg^2$) with envelopes spanning all four CSS/IR schemes and the standard $K_\perp$-space $\mu_0^2 \in [\Qs^2, 2\Qsg^2]$ variations, comparing MV ($\Delta\YP=0$) and ciBK ($C^2=6.5, \Delta\YP=3$) at (a) $Q = 10\text{ GeV}$ and (b) $Q = 40\text{ GeV}$ for $x = 0.10$.}
\label{fig:overlapping_bands}
\end{figure}

To test whether the rightward shift of the single-gap spectrum survives theoretical uncertainties from infrared CSS prescriptions and DGLAP turn-on thresholds, we adopt our momentum-conserving common-threshold baseline $\mu_0^2 = \Qsg^2(\YP)$ together with the $C^2 = 6.5$ ciBK benchmark ($\Delta\YP = 3$), and we construct envelopes spanning all four CSS/IR schemes ($K_\perp$-space, $K_\perp$-space with $h_q(\ell_\perp)$, $b_\perp$-space, and DLA) alongside the standard $K_\perp$-space threshold variations $\mu_0^2 \in [\Qs^2(\YP), 2\Qsg^2(\YP)]$. As shown in Fig.~\ref{fig:overlapping_bands}, the resulting MV ($\Delta\YP = 0$) and ciBK ($\Delta\YP = 3$) bands overlap across most of the semi-hard peak region $K_\perp \sim 0.4\text{--}2\text{ GeV}$ (with four-scheme half-spreads reaching $\pm 13.5\%\text{--}\pm 25.0\%$ at $K_\perp = 0.5\text{ GeV}$ and $\pm 9.6\%\text{--}\pm 14.9\%$ at $K_\perp = 2.0\text{ GeV}$). Absolute peak positions at a single rapidity gap are therefore too scheme-dependent to serve by themselves as a precision diagnostic of gluon saturation.

\begin{figure}[t]
\centering
\includegraphics[width=0.96\textwidth]{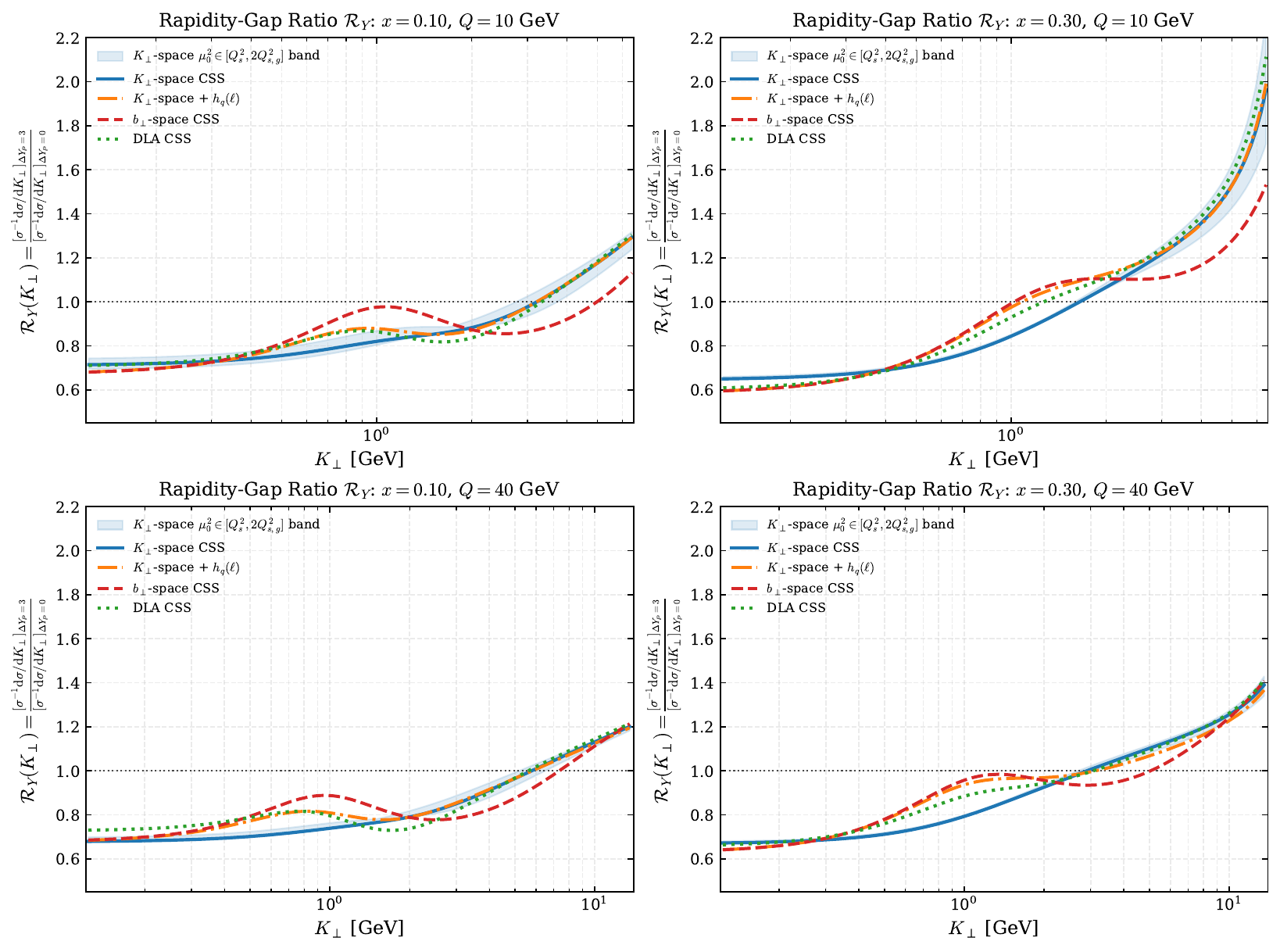}
\caption{Double-rapidity-gap normalised ratio $\mathcal{R}_Y(K_\perp)$ of Eq.~\eqref{eq:RY_def} across all four CSS/IR schemes (lines) and the standard $K_\perp$-space threshold band $\mu_0^2 \in [\Qs^2, 2\Qsg^2]$ (shading) at $Q = 10\text{ GeV}$ (top) and $Q = 40\text{ GeV}$ (bottom). Low-$K_\perp$ depletion ($\mathcal{R}_Y < 1$) is consistent across all schemes, whereas intermediate- and high-$K_\perp$ behaviour shows residual scheme and pairing sensitivity.}
\label{fig:ratio_RY}
\end{figure}

To separate the robust low-momentum signal from scheme-dependent peak shifts, we consider the double-rapidity-gap normalised ratio at fixed $(x,Q)$,
\begin{equation}
\mathcal{R}_Y(x,K_\perp,Q)
\equiv \frac{\left[\frac{1}{\sigma_{\mathrm{diff}}}\frac{\dd\sigma_{\mathrm{diff}}}{\dd K_\perp}\right]_{\Delta\YP=3,\,\mathrm{ciBK}\;(C^2=6.5)}}{\left[\frac{1}{\sigma_{\mathrm{diff}}}\frac{\dd\sigma_{\mathrm{diff}}}{\dd K_\perp}\right]_{\Delta\YP=0,\,\mathrm{MV}}},
\label{eq:RY_def}
\end{equation}
shown in Fig.~\ref{fig:ratio_RY}. A careful point-by-point inspection reveals two distinct momentum regimes. At low transverse momentum ($K_\perp \simeq 0.5\text{ GeV}$), every CSS representation predicts a clear saturation depletion ($\mathcal{R}_Y \simeq 0.70\text{--}0.83$): the four-scheme half-spread drops from $13.5\%\text{--}25.0\%$ in the single-gap spectrum to $2.4\%\text{--}6.1\%$ in $\mathcal{R}_Y$ (e.g.\ at $K_\perp = 0.5\text{ GeV}$ and $Q = 10\text{ GeV}$, $\mathcal{R}_Y = 0.792 \pm 3.6\%$ at $x=0.10$ and $0.734 \pm 2.4\%$ at $x=0.30$; switching from Eq.~\eqref{eq:norm_sidis} to finite-window area normalisation over $K_\perp < Q$ yields $\pm 3.4\%\text{--}\pm 6.7\%$ while preserving the suppression).

In the intermediate peak and transition region ($K_\perp \sim 1\text{--}2\text{ GeV}$), however, the scheme uncertainty does \emph{not} universally cancel. Around $K_\perp \simeq 1\text{ GeV}$, where the MV and ciBK peaks cross at slightly different momenta in different schemes, the ratio half-spread can actually exceed the single-gap spread: for instance, at $x = 0.10, Q = 40\text{ GeV}$ and $K_\perp = 0.99\text{ GeV}$, the four-scheme half-spread grows from $6.63\%$ (MV) and $7.70\%$ (ciBK) to $9.26\%$ in $\mathcal{R}_Y$ (and similarly from $4.63\%$ to $9.23\%$ at $x = 0.30, Q = 40\text{ GeV}$). Furthermore, because our baseline pairs each gap with its own adjoint saturation scale ($\mu_0^2 = 2.00\text{ GeV}^2$ for MV versus $4.12\text{ GeV}^2$ for ciBK), the infrared regulator $h(\ell_\perp;\mu_0)$ changes between numerator and denominator. Holding a fixed common threshold $\mu_0^2 = 2.0\text{ GeV}^2$ for both gaps preserves the low-$K_\perp$ depletion at $K_\perp = 0.5\text{ GeV}$ across all four schemes, but at $x = 0.30, Q = 40\text{ GeV}, K_\perp = 2.0\text{ GeV}$ it shifts three of the four schemes ($K_\perp + h_q$, $b_\perp$, and DLA) from $\mathcal{R}_Y = 0.943\text{--}0.970$ (mean $0.949$) to $1.045\text{--}1.050$. Thus, while the low-$K_\perp$ suppression below $\Qs$ is a solid consequence of saturation-scale growth, the precise crossover momentum where $\mathcal{R}_Y$ crosses unity depends on the threshold-pairing prescription.

Finally, we emphasise the kinematic constraint governing experimental access to a rapidity-gap shift $\Delta\YP$ at fixed $(x,Q)$ and electron-nucleon centre-of-mass energy $\sqrt{s_{eN}}$. Since $x_{\mathrm{Bj}} = x\,\xP = Q^2/(y\,s_{eN})$ with inelasticity $y \le 1$, requiring both $\xP^{(0)}$ and $\xP^{(3)} = e^{-\Delta\YP}\xP^{(0)}$ to lie within the physical phase space implies
\begin{equation}
\xP^{(0)} \ge \frac{e^{\Delta\YP} Q^2}{s_{eN}\, x}, \qquad
Q \le \sqrt{s_{eN}\, x\, e^{-(Y_0 + \Delta\YP)}}.
\label{eq:kin_reach}
\end{equation}
For $\Delta\YP = 3$ and $x = 0.10, Q = 10\text{ GeV}$, even the top EIC electron-proton energy ($\sqrt{s_{ep}} = 140\text{ GeV}$) demands $\xP^{(0)} \ge 1.025 > 1$, and electron-gold collisions ($\sqrt{s_{eN}} = 89\text{ GeV}$) at $x = 0.30$ require $\xP^{(0)} \ge 0.845$, outside the small-$\xP$ diffractive domain. Accordingly, the $Q = 10$ and $40\text{ GeV}$ curves in Figs.~\ref{fig:eic_sidis}--\ref{fig:ratio_RY} should be viewed as theoretical hard-scale benchmarks (matching Ref.~\cite{Iancu:2512.11730}). Realistic double-gap measurements at the EIC will require lower virtualities (e.g.\ $Q \sim 2\text{--}4\text{ GeV}$) or shorter rapidity intervals ($\Delta\YP \sim 1\text{--}2$), whereas LHeC energies ($\sqrt{s_{eN}} \sim 1.3\text{ TeV}$) provide common phase space for $\Delta\YP = 3$ up to $Q \sim 10\text{--}20\text{ GeV}$ (for $Y_0 \simeq 4$). Direct comparison with future data will also require finite-$R_{\mathrm{jet}}$ jet functions (or hadron fragmentation functions), fixed-order $Y$-term matching, longitudinal-photon ($\gamma^*_L$) higher-twist terms at $x \gtrsim 0.5$, and heavy-flavour thresholds ($N_f = 3 \to 4$) at high $Q$.

\section{Conclusions and perspectives}
\label{sec:conclusions}

Building on the tree-level quark DTMD and coupled inhomogeneous DGLAP framework of Ref.~\cite{Hauksson:2024bvv} and the three-representation CSS methodology developed for the gluon channel in Ref.~\cite{Iancu:2512.11730}, we have analysed the coupled quantum evolutions of the diffractive quark TMD within the CGC effective theory, combining ciBK evolution over $\YP$, coupled $q\text{--}g$ DGLAP evolution, and CSS resummation in $K_\perp$-space, $b_\perp$-space, and DLA.

Our two primary quark-specific results cannot be inferred from the gluon channel by replacing $N_c$ with $C_F$. On the analytical side, we proved that for any fixed $x\in(0,1)$ and any smooth dipole amplitude with finite moments $I_n = \int_0^\infty \dd R\, R^n S(R)$, the Fourier transform of the tree-level quark DTMD obeys an exact, strictly positive $+8x^2 I_3/[\pi^2(1-x)^2 b_\perp^6]$ asymptotic law at $b_\perp \gg 1/\Qst(x)$, with a subleading $b_\perp^{-2}$ correction whose sign flips at $x \simeq 0.8914$ in the MV model. This behaviour persists under GBW, MV, and ciBK inputs, guarantees convergence of the $b_\perp$-space CSS transform without non-perturbative Sudakov regulators, and---combined with our derivation of the $+4I_1/(\pi b_\perp^4)$ tail of the inclusive small-$x$ sea-quark TMD---completes the four-step large-$b_\perp$ hierarchy $1/b_\perp^2 \to 1/b_\perp^4 \to 1/b_\perp^6 \to 1/b_\perp^8$. We also verified the exact cancellation of $\gamma_q = 3/4$ inside the DLA prefactor, clarified that exact disk-area closure holds strictly within DLA, and showed that homogeneous momentum conservation in the coupled DGLAP system requires a common infrared threshold $\mu_{0,q}^2 = \mu_{0,g}^2 = \mu_0^2$.

On the numerical side, after enforcing consistent single-logarithmic virtual evolution in both tree-level channels, we confirmed that the weaker quark cusp factor $C_F/N_c = 4/9$ yields narrower tree-level Sudakov broadening than in the gluon channel ($\langle K_\perp\rangle = 4.54$ versus $7.77\text{ GeV}$ at $x=0.10, Q=40\text{ GeV}$). Once coupled DGLAP evolution is included, the strictly positive $g\to q\bar{q}$ feeding channel strongly stabilises the quark CSS boundary condition $F_{q,0}$ against large-$K_\perp$/large-$x$ negativity: in the split-threshold MV baseline at $K_\perp = 10\text{ GeV}$, it raises the zero crossing by a factor of $2.48$ relative to single-component quark evolution ($0.0972 \to 0.2414$, or $2.26\times$ at common $\mu_0^2=2\text{ GeV}^2$) and places it $11.0$ times above the coupled gluon threshold ($0.0219$), with ciBK evolution adding a further $+31.1\%$ ($C^2=1$ split) or $+25.8\%$ ($C^2=6.5$ common) upward shift. We also showed that inserting the infrared regulator $h_q(\ell_\perp)$ into the $K_\perp$-space kernel accounts for the dominant part of the peak shift relative to $b_\perp$-space at $x \ge 0.20$, and verified that the pedagogical DLA+ prescription restores positivity for all $K_\perp < Q$.

Finally, in our benchmark study of ciBK evolution over $\Delta\YP = 3$ at $Q = 10$ and $40\text{ GeV}$, we found that infrared scheme and threshold uncertainties overlap in absolute single-gap spectra. In the double-rapidity-gap ratio $\mathcal{R}_Y(K_\perp)$, low-momentum depletion ($\mathcal{R}_Y \simeq 0.70\text{--}0.83$ around $K_\perp = 0.5\text{ GeV}$) is consistent across all four CSS/IR schemes, both co-evolving and fixed threshold pairings, and both normalisation conventions. By contrast, in the intermediate peak and transition region ($K_\perp \sim 1\text{--}2\text{ GeV}$), the scheme spread can exceed the single-gap spread and the sign of $\mathcal{R}_Y - 1$ depends on whether $\mu_0$ co-evolves with $\Qsg(\YP)$. Reaching two rapidity gaps separated by $\Delta\YP$ at a real collider further requires $\xP^{(0)} \ge e^{\Delta\YP} Q^2/(s_{eN} x)$, which restricts EIC double-gap measurements to lower $Q$ or smaller $\Delta\YP$ while leaving wider common coverage at LHeC energies.

Natural next steps include computing the complete NLO diffractive single-inclusive jet cross-section in the CGC with finite jet radius $R_{\mathrm{jet}}$~\cite{Caucal:2024vbv} and systematic fixed-order $Y$-term matching, extending the coupled DGLAP+CSS framework to massive charm and bottom diffractive TMDs, and combining the evolved quark and gluon DTMDs to predict diffractive di-jet imbalances in $eA$ collisions at the EIC~\cite{AbdulKhalek:2021gbh} and ultra-peripheral heavy-ion collisions at the LHC~\cite{CMS:2022lbi,ATLAS:2024mvt,Iancu:2023lel}.

\acknowledgments
This work is supported in part by the National Natural Science Foundation of China (NSFC) under Grant No.\ 1234710148, and in part by the China Postdoctoral Science Foundation under Grant No.\ 2023M742098.

\appendix
\section{Tree-level quark DTMD in \texorpdfstring{$b_\perp$}{b\_perp}-space and inclusive sea-quark tail}
\label{app:bspace}

In this appendix we derive the exact $+1/b_\perp^6$ asymptotic theorem~\eqref{eq:b6_theorem}, its subleading $b_\perp^{-2}$ correction~\eqref{eq:b6_subleading}, and the $+4I_1/(\pi b_\perp^4)$ large-$b_\perp$ tail of the inclusive small-$x$ sea-quark TMD.

Starting from the subtracted dipole representation~\eqref{eq:QP_sub}, we expand the Bessel functions for $K_\perp R \ll 1$ and $MR = a K_\perp R \ll 1$ (with $a \equiv \sqrt{x/(1-x)}$):
\begin{align}
J_1(K_\perp R) &= \frac{K_\perp R}{2} - \frac{K_\perp^3 R^3}{16} + \mathcal{O}(K_\perp^5 R^5), \\
K_1(MR) &= \frac{1}{MR} + \frac{MR}{2}\ln\frac{MR}{2} + \frac{M^3 R^3}{16}\ln\frac{MR}{2} + (\text{analytic in } M^2 R^2).
\end{align}
Substituting these expansions into Eq.~\eqref{eq:QP_sub} and keeping all terms up to $K_\perp^6 \ln K_\perp^2$ yields
\begin{equation}
\QP(x,K_\perp^2)
= \sqrt{x(1-x)} - \frac{a}{2} I_1 K_\perp^2 - \frac{a^3}{8} I_3 K_\perp^4 \ln K_\perp^2
+ \frac{a^3(1-a^2)}{64} I_5 K_\perp^6 \ln K_\perp^2 + (\text{analytic}),
\label{eq:QP_exp}
\end{equation}
where $I_n \equiv \int_0^\infty \dd R\, R^n S(R)$ is finite for any dipole $S$-matrix decaying faster than any inverse power of $R$ at $R \gg 1/\Qs$ (such as GBW, MV, or ciBK solutions). Squaring Eq.~\eqref{eq:QP_exp} and dividing by $2\pi(1-x)$ gives the leading and subleading small-$K_\perp$ non-analytic terms of $\PsiP(x,K_\perp^2)$:
\begin{align}
\PsiP(x,K_\perp^2)\Big|_{\text{non-an}}
&= -\frac{x^2 I_3}{8\pi(1-x)^2}\, K_\perp^4 \ln K_\perp^2 \nonumber\\
&\quad + \frac{x^2}{16\pi(1-x)^2}\left[\frac{I_1 I_3}{1-x} + \frac{(1-a^2) I_5}{4}\right] K_\perp^6 \ln K_\perp^2
+ \mathcal{O}\!\left(K_\perp^8 \ln^2 K_\perp^2\right),
\label{eq:PsiP_nonan}
\end{align}
where the $K_\perp^6 \ln K_\perp^2$ coefficient arises from two cross terms in $\QP^2$: the product of $-(a/2) I_1 K_\perp^2$ with $-(a^3/8) I_3 K_\perp^4 \ln K_\perp^2$, and the product of $\sqrt{x(1-x)}$ with the $K_\perp^6 \ln K_\perp^2$ piece of $\QP$.

To transform Eq.~\eqref{eq:PsiP_nonan} to $b_\perp$-space, we recall the standard two-dimensional distributional identity
\begin{equation}
\int \frac{\dd^2\Kvec}{(2\pi)^2}\, e^{i\Kvec\cdot\bvec}\,\ln K_\perp^2
= -\frac{1}{b_\perp^2}\int \frac{\dd^2\Kvec}{(2\pi)^2}\, e^{i\Kvec\cdot\bvec}\,\nabla_K^2\ln K_\perp^2
= -\frac{1}{\pi b_\perp^2} \qquad (b_\perp > 0),
\label{eq:FT_log}
\end{equation}
while every purely analytic power $K_\perp^{2n}$ transforms into $(-\nabla_b^2)^n \delta^{(2)}(\bvec)$ and vanishes identically for $b_\perp > 0$. Applying $(-\nabla_b^2)^m$ to Eq.~\eqref{eq:FT_log} via $\nabla_b^2 b_\perp^{-p} = p^2 b_\perp^{-p-2}$ yields
\begin{equation}
\int \frac{\dd^2\Kvec}{(2\pi)^2}\, e^{i\Kvec\cdot\bvec}\, K_\perp^{2m} \ln K_\perp^2
= \frac{(-1)^{m+1} \left(2^m\, m!\right)^2}{\pi\, b_\perp^{2m+2}},
\end{equation}
which gives $-64/(\pi b_\perp^6)$ for $m=2$ and $+2304/(\pi b_\perp^8)$ for $m=3$. Inserting these two transforms into Eq.~\eqref{eq:PsiP_nonan} immediately produces both the exact $+1/b_\perp^6$ theorem~\eqref{eq:b6_theorem} and its relative $b_\perp^{-2}$ correction~\eqref{eq:b6_subleading}. Notice that the ratio of the $m=3$ and $m=2$ transform prefactors is $-36/b_\perp^2$, which combines with the minus sign in Eq.~\eqref{eq:PsiP_nonan} to give the $+36/b_\perp^2$ prefactor in Eq.~\eqref{eq:b6_subleading}.

For the inclusive small-$x$ sea-quark TMD in the colour-dipole picture~\cite{Marquet:2009ca,Xiao:2017yya}, the dimensionless momentum distribution is proportional to
\begin{equation}
F_{q,\mathrm{inc}}^{(0)}(K_\perp^2)
= \int \dd^2\qvec_\perp\,\mathcal{F}_{\mathrm{dip}}(q_\perp^2)
\left[2 - \frac{2\Kvec\cdot(\Kvec-\qvec_\perp)}{|\Kvec-\qvec_\perp|^2 - K_\perp^2}\ln\frac{|\Kvec-\qvec_\perp|^2}{K_\perp^2}\right],
\label{eq:Fq_inc}
\end{equation}
where $\mathcal{F}_{\mathrm{dip}}(q_\perp^2) = \int \frac{\dd^2\rvec}{(2\pi)^2} e^{-i\qvec_\perp\cdot\rvec} S(r)$ satisfies $\mathcal{F}_{\mathrm{dip}}(0) = I_1/(2\pi)$. Expanding the integrand for $K_\perp \ll q_\perp$ and averaging over the azimuthal angle $\phi$ between $\Kvec$ and $\qvec_\perp$ gives
\begin{equation}
\left\langle \frac{2(K_\perp^2 - K_\perp q_\perp \cos\phi)}{q_\perp^2 - 2K_\perp q_\perp \cos\phi}
\left[\ln\frac{q_\perp^2}{K_\perp^2} - \frac{2K_\perp \cos\phi}{q_\perp}\right] \right\rangle_\phi
= +\frac{2 K_\perp^2}{q_\perp^2} + \mathcal{O}\!\left(\frac{K_\perp^4}{q_\perp^4}\right).
\label{eq:inc_azim}
\end{equation}
Integrating over the logarithmic interval $K_\perp < q_\perp \lesssim \Qs$ yields
\begin{equation}
-\int_{K_\perp}^{\Qs} \dd^2\qvec_\perp\,\mathcal{F}_{\mathrm{dip}}(q_\perp^2)\,\frac{2K_\perp^2}{q_\perp^2}
\simeq -2\pi \mathcal{F}_{\mathrm{dip}}(0)\, K_\perp^2 \ln\frac{\Qs^2}{K_\perp^2}
= +I_1 K_\perp^2 \ln K_\perp^2 + \mathrm{const}\cdot K_\perp^2,
\end{equation}
where the minus sign originates from subtracting the second term inside Eq.~\eqref{eq:Fq_inc}. Hence $F_{q,\mathrm{inc}}^{(0)}(K_\perp^2) = 2 + I_1 K_\perp^2 \ln(K_\perp^2/\mu^2) + C_\mu K_\perp^2 + \mathcal{O}(K_\perp^4 \ln^2 K_\perp^2)$. Applying the $m=1$ transform ($+4/(\pi b_\perp^4)$) then gives $\tilde{F}_{q,\mathrm{inc}}^{(0)}(b_\perp^2) \simeq +4 I_1 / (\pi b_\perp^4)$ at $b_\perp \gg 1/\Qs$ (in Fig.~\ref{fig:bspace_and_ir}(a), the normalisation $\tilde{F}_{q,\mathrm{inc}}^{(0)}(0)$ is evaluated with an upper integration cutoff $K_{\max} = 50\text{ GeV}$).

\section{Fixed-coupling DLA maxima, power moments, and logarithmic moments}
\label{app:moments}

To gain analytic intuition for the Sudakov broadening of the quark DTMD, we examine the fixed-coupling ($\bar{\alpha}_F \equiv \alpha_s C_F/\pi \ll 1$), fixed-DPDF hard-tail limit of the DLA solution~\eqref{eq:Fq_dla_sol} at $\Qs \ll K_\perp \ll Q$. Changing variables to $u \equiv \ln(Q^2/K_\perp^2) \in [0,\infty)$, the normalised probability density reads
\begin{equation}
p(u) = \frac{\bar{\alpha}_F}{2}\, u\, e^{-\bar{\alpha}_F u^2/4}, \qquad \int_0^\infty p(u)\,\dd u = 1.
\label{eq:pu_dla}
\end{equation}
Maximising the weighted distribution $(K_\perp^2/Q^2)^n F_q(x,K_\perp^2,Q^2) \propto u\, e^{(1-n)u - \bar{\alpha}_F u^2/4}$ leads to the quadratic equation $\frac{1}{2}\bar{\alpha}_F u^2 + (n-1)u - 1 = 0$, whose positive root is
\begin{equation}
\ln\frac{Q^2}{(K_\perp^{\max})^2}
= \frac{1 - n + \sqrt{(1-n)^2 + 2\bar{\alpha}_F}}{\bar{\alpha}_F}.
\label{eq:dla_max}
\end{equation}
In particular, the radial distribution $K_\perp F_q$ ($n = 1/2$) peaks at $u = (1 + \sqrt{1 + 8\bar{\alpha}_F})/(2\bar{\alpha}_F) \simeq 1/\bar{\alpha}_F$, while $K_\perp^2 F_q$ ($n = 1$) peaks at $u = \sqrt{2/\bar{\alpha}_F}$.

The power moments (which are dominated by the upper tail $K_\perp \sim Q$) and the logarithmic moments (which directly probe the Sudakov exponent) evaluate in closed form from Eq.~\eqref{eq:pu_dla}:
\begin{equation}
\left\langle \frac{K_\perp^{2n}}{Q^{2n}} \right\rangle
= \int_0^\infty e^{-nu}\, p(u)\,\dd u
\simeq \frac{\bar{\alpha}_F}{2 n^2}
\qquad \left(\text{so }\; \frac{\langle K_\perp \rangle}{Q} = 2\bar{\alpha}_F + \mathcal{O}(\bar{\alpha}_F^2)\right),
\label{eq:dla_power_mom}
\end{equation}
and
\begin{equation}
\left\langle \ln^n\frac{Q^2}{K_\perp^2} \right\rangle
= \int_0^\infty u^n\, p(u)\,\dd u
= \frac{2^n\,\Gamma\!\left(\frac{n}{2}+1\right)}{\bar{\alpha}_F^{n/2}},
\qquad \text{with }\;
\left\langle \ln\frac{Q^2}{K_\perp^2} \right\rangle = \sqrt{\frac{\pi}{\bar{\alpha}_F}}.
\label{eq:dla_log_mom}
\end{equation}
Comparing Eq.~\eqref{eq:dla_power_mom} with the gluon result $\langle K_\perp \rangle/Q \simeq 2\bar{\alpha}_s$ of Ref.~\cite{Iancu:2512.11730} immediately explains the narrower tree-level Sudakov broadening of the quark DTMD by the Casimir ratio $C_F/N_c = 4/9$ observed in Fig.~\ref{fig:moments}(a).


\end{document}